\documentclass[fleqn,usenatbib]{mnras}
\usepackage{newtxtext,newtxmath}
\usepackage[T1]{fontenc}
\DeclareRobustCommand{\VAN}[3]{#2}
\let\VANthebibliography\thebibliography
\def\thebibliography{\DeclareRobustCommand{\VAN}[3]{##3}\VANthebibliography}
\usepackage{graphicx}	
\usepackage{amsmath}	

\title[DM Hosts of AGN]{Extracting Host Dark Matter Halos of Quasars at Intermediate Redshifts: A Combined Clustering and Luminosity Function Based Approach}

\author[Chowdhary et al.]{
Anirban Chowdhary,$^{1}$\thanks{E-mail: anirbanchowdhary1@gmail.com}
Suchetana Chatterjee,$^{1}$\thanks{E-mail: suchetana.astro@presiuniv.ac.in}
and Dweepsa Das$^{1}$
\\
$^{1}$School of Astrophysics, Presidency University, 86/1 College Street, Kolkata 700073, India}

\date{Accepted 2026 December 09. Received 2026 December 09; in original form 2026 September 09}
\pubyear{2026}

\begin{document}
\label{firstpage}
\pagerange{\pageref{firstpage}--\pageref{lastpage}}
\maketitle

\begin{abstract}
The halo occupation distribution (HOD) has been widely used as a framework for understanding the co-evolution of active galactic nuclei (AGN) and their host dark matter halos, but collapsing the accretion state of a halo's black hole population into a single occupation number above a luminosity threshold discards physically important information about duty cycles and fueling modes. We use a new definition of the conditional luminosity function (CLF) of AGN, a generalization of the AGN HOD, and measure it directly from the IllustrisTNG simulation over $0.1 \le z \le 3$. We show that a two-component model consisting of a Schechter function plus a constrained lognormal term provides a good description of the CLF across the halo mass and redshift range, with the lognormal component required to capture a bright-end excess. Using a joint Markov Chain Monte Carlo analysis of the global AGN luminosity function and real-space two-point correlation function, we investigate which components of the CLF can be identified from these complementary observables. With a simple analytic prescription for redshift evolution, the model reproduces the non-monotonic halo-mass dependence of the AGN occupation and the large-scale clustering to $z\sim2$. This demonstrates that complete inference of the halo--AGN connection requires multiple observables with complementary sensitivity to luminosity abundance, halo environment, satellite occupation, and intra-halo spatial structure, and that physical reconstruction requires an optimal combination of observables.
\end{abstract}

\begin{keywords}
galaxies: active -- quasars: supermassive black holes --
galaxies: luminosity function, mass function --
large-scale structure of Universe -- methods: statistical
\end{keywords}

\section{Introduction}

The Halo Occupation Distribution (HOD) framework 
has been widely used as a statistical description of the relationship between galaxies and
their host dark matter halos
\citep[e.g.,][]{Peacock&Smith2000,seljak00, Berlind&Weinberg2002,zhengetal2005,coiletal07}.
It describes the distribution of galaxies occupying halos of a
given mass and has been successfully used to model galaxy clustering and
lensing. HOD models have also been applied to AGN to constrain their
clustering, duty cycles, and typical host halo masses
\citep[e.g.,][]{singhetal17, dipompeoetal16, mitraetal18, comparatetal23, Prada_2025}.

For AGN, however, the occupation can depend strongly on redshift and luminosity. AGN
luminosity traces the instantaneous accretion state of the central black hole
and is affected by variability, stochastic fueling, and different accretion
modes \citep[e.g.,][]{chatterjeeetal12, Hickox2014,Schawinski2015,a&h11, Chowdhary&Chatterjee2025,alexanderetal25}. The HOD also depends on
the relative contributions of central and satellite AGN, and the abundance and spatial distribution of satellites within halos. AGN with similar
host halo masses can span a broad luminosity distribution, while the
luminosity distribution itself can vary systematically with halo mass and
redshift. Hydrodynamical simulations show that the occupation of central AGN can decline at 
high halo masses, where feedback and other processes suppress black-hole accretion \citep[e.g.,][]{Weinberger2018,Habouzit2021,Chowdhary&Chatterjee2025,alexanderetal25}, while conventional
HOD models generally impose a monotonic halo-mass dependence \citep[e.g.,][]{degrafetal11a, chatterjeeetal12,Richardsonetal13}.
For luminosity-selected AGN, conventional HOD formalisms compress the luminosity distribution into an integrated occupation above a luminosity threshold. Thus, information about variation of AGN activity with luminosity at a fixed halo mass is lost in this approach. In a complementary method, the conditional luminosity function (CLF) provides a natural  generalization of the HOD framework for a luminosity-resolved 
description of the AGN-halo connection \citep{vandenboschetal03, yangetal03, chatterjeeetal12, degrafetal10, ballantyne17b, Bhowmicketal19, mandv25}.

In the context of observations too, it is important to identify an optimal set of observables to extract the physical AGN-halo relation. Different observable statistics can be regarded as different projections of the underlying AGN-halo physical connection. The global AGN luminosity function (LF) constrains the abundance and luminosity 
distribution of AGN, but integrates over halo mass and therefore does not uniquely
determine their host-halo distribution. Large-scale clustering provides information
about the halo environments of AGN through their effective halo bias, but compresses
the luminosity distributions within the halo-mass bins. Clustering on small scales provides
information through central-satellite and 
satellite-satellite pairs and the spatial distribution of satellites. Other observables, such as galaxy-AGN lensing, and galaxy-AGN cross-correlations along with complex multi tracer halo models, can provide a more complete picture of large scale structure formation and galaxy evolution \citep{Cooray2002, a&c21}. 

Using the IllustrisTNG and SIMBA simulations, \citet{Chowdhary&Chatterjee2025} showed that a
conventional five-parameter HOD can reproduce the measured two-point
correlation function of luminosity-selected AGN to a significant accuracy, while recovering a
qualitatively incorrect underlying occupation. In particular, at intermediate redshifts, the central
occupation peaks near $M_{\mathrm{h}}\sim10^{12}\,M_{\odot}$ and declines toward group and cluster scales, whereas the conventional monotonic HOD imposes a theoretical bias. However, at high redshifts, the decline of AGN occupation at a characteristic mass scale is not observed and its halo-mass dependence remains broadly consistent with the conventional HOD form in hydrodynamical simulations \citep{Chowdhary&Chatterjee2025}. This poses a further challenge in extracting the host halos of AGN from a sample with relatively broader redshift coverage. Therefore, it is understood that the clustering signal alone cannot uniquely
identify the underlying occupation. This further demonstrates that a successful
description of an observable does not necessarily imply a unique recovery of
the physical halo--AGN connection. 

In this work, we utilize the IllustrisTNG simulations to characterize the CLF of AGNs, separately, for the central and satellite populations to assess its modeling predictability in extracting the host halo distributions of quasars and AGN. Using the CLF formalism, we constrain the non-monotonic halo-mass dependence of central AGN activity, allowing us to extract host halo properties of AGN in the intermediate redshifts ($z \sim 2$). Our paper is organized as follows. We measure the CLF directly from the TNG300-1 simulation across a wide range of halo mass and redshift (Section~\ref{sec:simulations}), develop a parametric description of its luminosity dependence (Section~\ref{sec:model}), and quantify the mass and redshift dependence of its parameters (Sections~\ref{sec:massmodel} and~\ref{sec:zmodel}). We then test whether this analytic description can be constrained from observable summary statistics by performing a joint Markov Chain Monte Carlo inference using the global AGN luminosity function and the real-space two-point correlation function as complementary inputs (Section~\ref{sec:inference}). We use this analysis to assess which components of the AGN--halo connection are constrained by these observables and which remain degenerate. We discuss the physical implications of the recovered CLF, its connection to the central AGN quenching identified by \citet{Chowdhary&Chatterjee2025}, and the prospects of applying this framework to observational measurements of the AGN luminosity function and clustering in current and future surveys (Section~\ref{sec:discussion}).

\begin{figure*}
    \centering
    \includegraphics[width=0.9\linewidth]{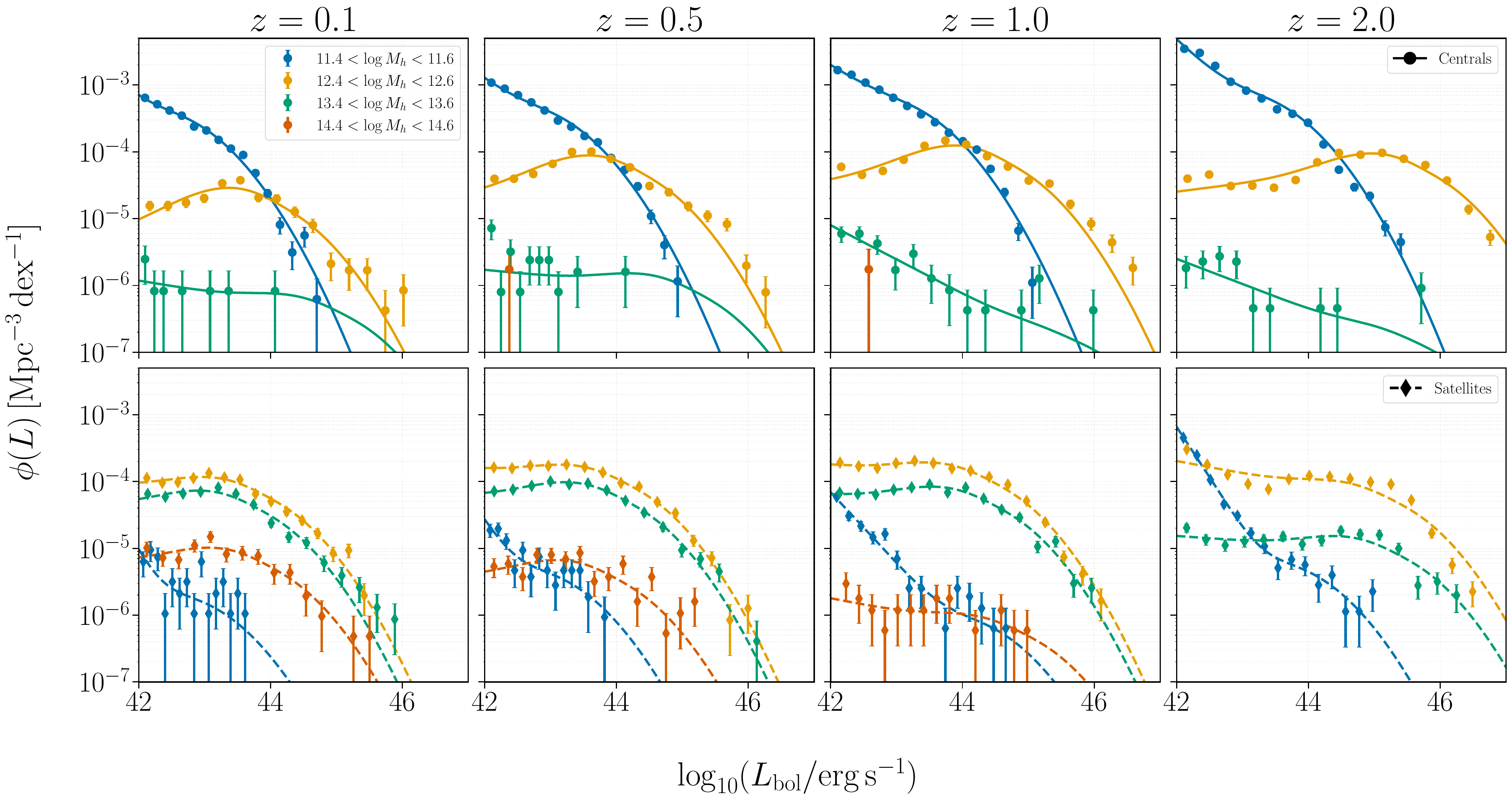}
    \caption{Conditional Luminosity Function (CLF) of the AGNs, $\mathrm \phi$ as defined in Eq.~\ref{eq:clf_phi}, in TNG300-1 at z=0.1,0.5,1, and 2. The upper and lower panels represent the CLF for the central and satellite AGNs respectively. Each CLF is measured within a logarithmic host halo mass bin of 0.2 dex. Colored markers show four representative halo mass bins. Solid lines represent the best fit parametric curve using the Schechter + fixed lognormal parametrisation defined in Section~\ref{sec:model}.}
    \label{fig:CLF}
\end{figure*}

\section{Simulations and Datasets}\label{sec:simulations}
For our work we use The Next Generation Illustris simulations (IllustrisTNG). Illustris TNG are a suite of hydro-dynamical simulations carried on large cosmological volumes. IllustrisTNG have been carried out in three different box sizes. In this work we use TNG300 with a periodic box sizes of L $\sim 205 h^{-1}$ Mpc. Initial conditions are consistent with \citet{Planck16}. IllustrisTNG uses the moving-mesh cosmological simulation code AREPO \citep{Springel10,Weinberger20}. The galaxy physics directly follows the framework used in Illustris simulations. IllustrisTNG however has updated descriptions for growth and feedback of SMBH, galactic winds, stellar evolution and chemical enrichment, among other important physics updates. For more details, we refer the reader to the IllustrisTNG repository \footnote{\url{https://www.tng-project.org/}} and references therein.

 An on the fly friends-of-friends (FoF) halo finder identifies the halos. Seed black holes of mass 8 $\times 10^{5} h^{-1} M_{\odot}$ are placed at the centers of halos whenever the halo crosses a threshold mass of $5 \times 10^{10} h^{-1} M_{\odot}$, and does not yet have a black hole. The black hole then dynamically grow by accretion and feeds back energy into the surrounding medium. For details about the accretion and feedback models used in IllustrisTNG refer to \citet{Springel2018,Pillepich2018,Nelson2018,Marinaccietal18,Naimanetal18,weinberger17a,weinbergeretal18}. 

\begin{figure*}
    \centering
    \includegraphics[width=0.8\linewidth]{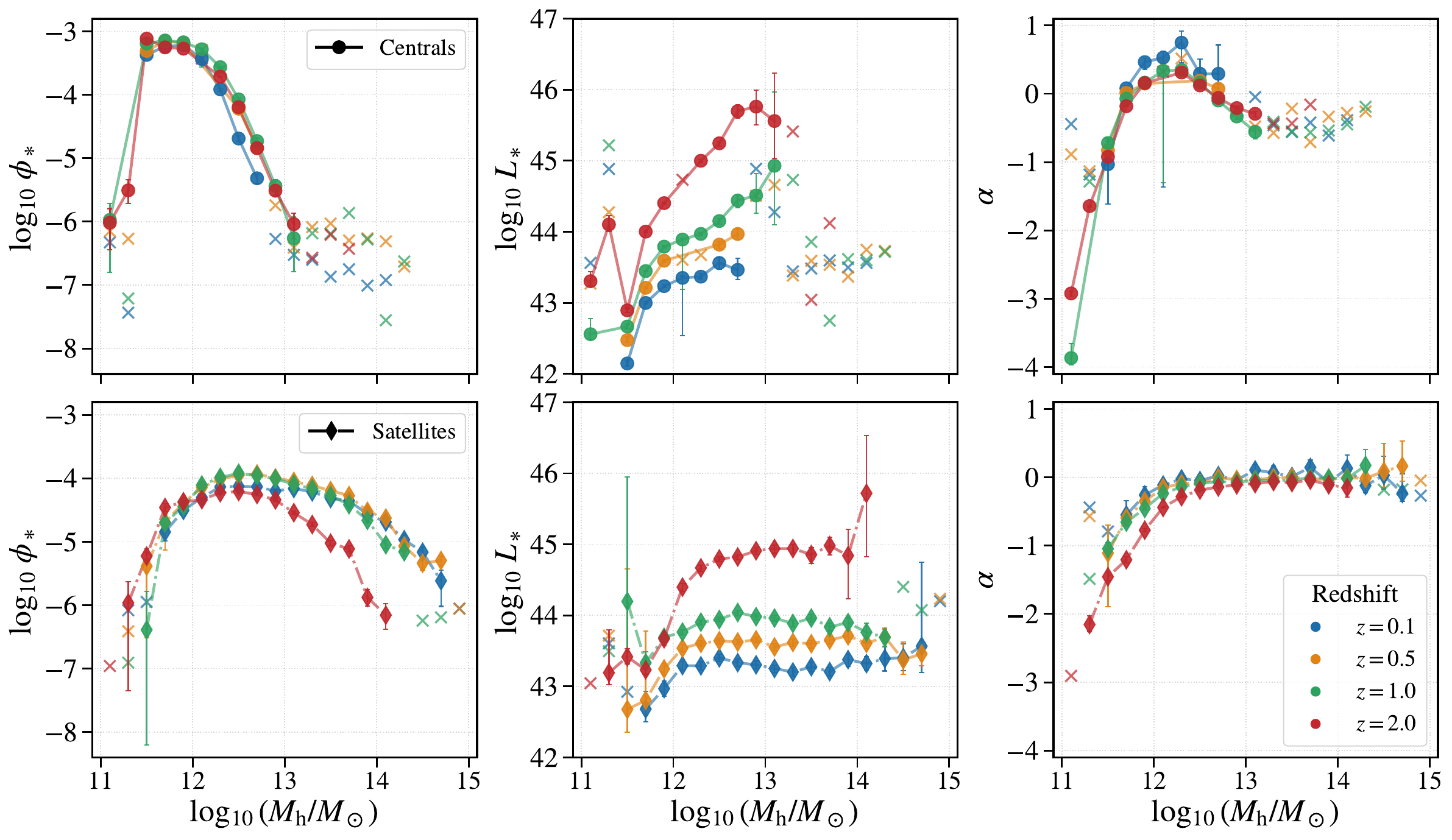}
    \caption{Evolution of the best-fit CLF parameters as a function of host halo
    mass for central (top) and satellite (bottom) AGN in TNG300-1. From left to
    right, the columns show the Schechter normalization $\log_{10}\phi_*$, the
    characteristic luminosity $\log_{10}L_*$, and the faint-end slope $\alpha$ of
    the constrained combined model (Eq.~\ref{eqn:combined}),
    fit to $\phi$ in each $(M_{\mathrm{h}},z)$ bin. Marker color
    denotes redshift, as indicated in the legend ($z=0.1,\,0.5,\,1,\,2$). Points
    with error bars show the posterior median and the $16$th--$84$th percentile
    range from the MCMC fits. Faded crosses are unconverged bins that are excluded 
    from the analysis.}
    \label{fig:clf_parameter_evolution}
\end{figure*}

 This study uses the group catalogs released by the TNG collaboration. Dark matter halos are found using FoF and \textsc{SUBFIND} \citep{Gadget2005} subhalo catalogs are used to identify galaxies. Halo masses are characterized by $M_{200}$, defined as the mass enclosed within a radius where the mean density equals 200 times the critical density. Only halos with $M_{200} > 10^{10}\,M_{\odot}$ are included to minimize effects of resolution. To avoid biases from black hole seeding, we exclude objects with $M_{\mathrm{BH}} < 10^{6}\,M_{\odot}$. We identify the AGN hosted by the central subhalo of each FoF group (the most massive SUBFIND subhalo) as the central AGN, every other AGN in the group are identified as satellite AGN. Throughout this work $M_{\rm h}\equiv M_{200}$ denotes the mass of the host FoF halo, for both central and satellite AGN. We use eleven TNG300-1 snapshots spanning $z=0.1$ to $z=3.0$ for our analysis. Figures~\ref{fig:CLF} and~\ref{fig:clf_parameter_evolution} show four representative redshifts $(z=0.1,0.5,1,2)$ for clarity. The full set is used in constructing and testing the mass and redshift dependent parameter model of Sections~\ref{sec:massmodel} and~\ref{sec:zmodel}. Bolometric luminosities are computed following \citet{Habouzit2022} and \citet{Chowdhary&Chatterjee2025}. Further details of sample construction are discussed in \citet[][Section~2.3]{Chowdhary&Chatterjee2025}. For comparison we also use the SIMBA, a suite of galaxy formation simulations \citep{Dave2019}, described in Appendix~\ref{app:simba}. 

\section{Formalism and Modeling}
\label{sec:clf_definition}
The Conditional Luminosity Function \citep[e.g.,][]{Yangetal2003, Ballantyne2017} describes the distribution of AGN luminosities as a function of host halo mass and redshift. We assume that the CLF depends on halo mass and redshift alone, and test the dependence on other halo properties (assembly bias) in Appendix~\ref{app:assembly}. All quantities are, in general, redshift dependent; however, for notational clarity we suppress the explicit redshift dependence unless required. In this work, we define the CLF as the AGN number density per unit logarithmic luminosity interval hosted by all halos within a finite halo mass bin \([M_{\mathrm{h}},\, M_{\mathrm{h}}+\Delta M_{\mathrm{h}}]\). In Appendix~\ref{app:gbr} we justify the usage of this normalization in modeling. We denote this quantity by

\begin{equation}\label{eq:clf_phi}
\phi(L \,|\, M_{\mathrm{h}})
\;\equiv\; \frac{1}{V_{box}}
\left.
\frac{\mathrm{d}N_{\mathrm{AGN}}}{\mathrm{d}\log L}
\right|_{[M_{\mathrm{h}},\, M_{\mathrm{h}}+\Delta M_{\mathrm{h}}]} .
\end{equation}

In practice, for a luminosity bin of width \(\Delta \log L\), the halo-mass-bin-integrated CLF is estimated as
\begin{equation}
\phi(L \,|\, M_{\mathrm{h}})
\;\approx\;\frac{1}{V_{box}}
\frac{
N_{\mathrm{AGN}}(L,\,L+\Delta \log L \,|\, M_{\mathrm{h}})
}{
\Delta \log L
},
\end{equation}
where \(N_{\mathrm{AGN}}(L,\,L+\Delta \log L \,|\, M_{\mathrm{h}})\) is the total number of AGN in the specified luminosity interval whose parent halos lie within the given halo mass bin.

This definition differs from the standard CLF commonly adopted in the literature \citep[e.g.][]{Yangetal2003,Cooray2006}, which we denote by \(\phi_{\mathrm{h}}(L|M_{\mathrm{h}})\). The two definitions are related by
\begin{equation}\label{eq:clf_definition}
\phi_{\mathrm{h}}(L|M_{\mathrm{h}})
=
\frac{
\phi(L|M_{\mathrm{h}})
}{
N_{\mathrm{h}}(M_{\mathrm{h}})
}\,V_{box},
\end{equation}
where \(N_{\mathrm{h}}(M_{\mathrm{h}})\) is the number of halos in the corresponding halo mass bin.

Throughout this work, we further decompose the CLF into contributions from central and satellite AGN,
\begin{equation}
\phi(L|M_{\mathrm{h}})
=
\phi_{\mathrm{c}}(L|M_{\mathrm{h}})
+
\phi_{\mathrm{s}}(L|M_{\mathrm{h}}),
\end{equation}

and model the two components independently.

\begin{figure*}
    \centering
    \includegraphics[width=0.9\linewidth]{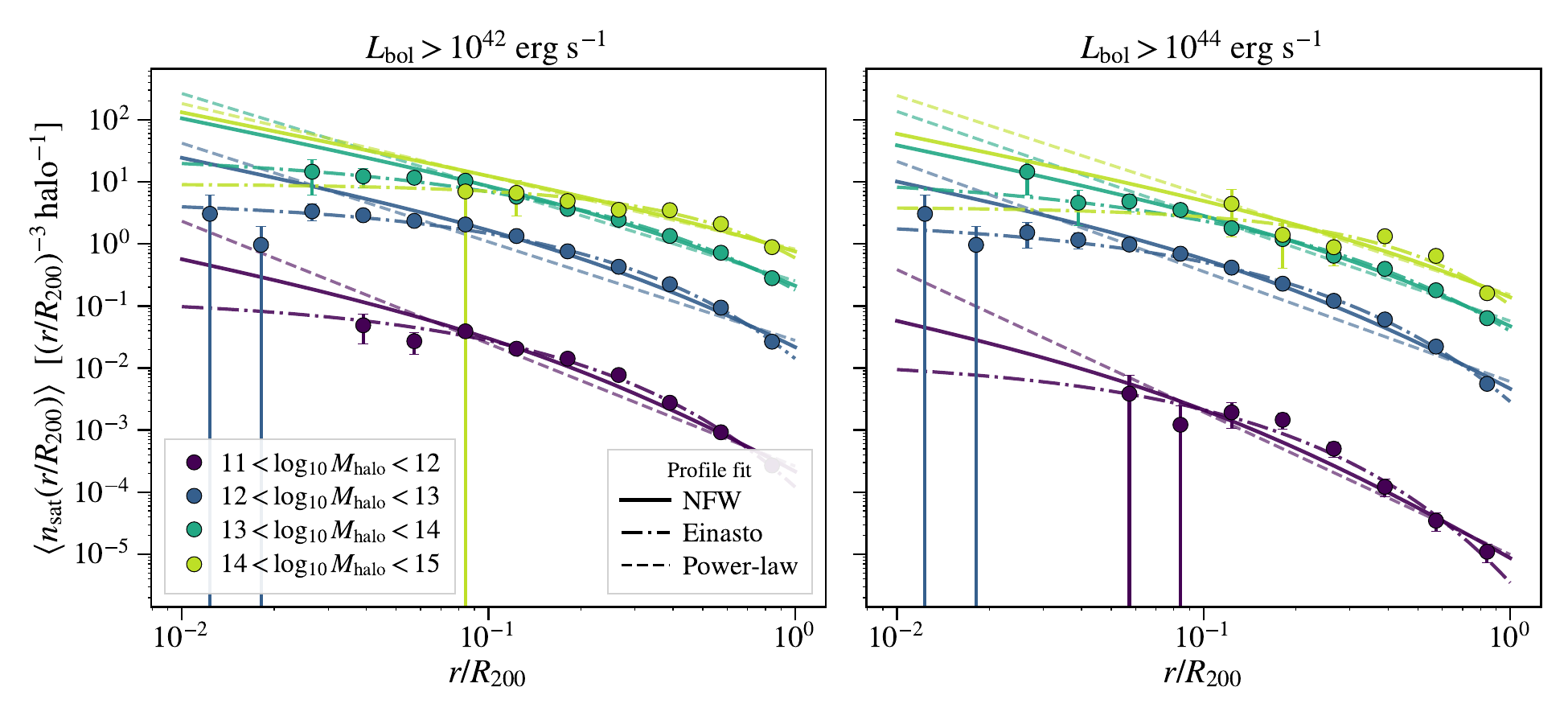}
    \caption{Radial number-density profiles of satellite AGN in TNG300-1 at $z=1$, in units of the host virial radius $r/R_{200}$, stacked in host halo mass bins (colours) for two luminosity thresholds (panels). Markers with $1\sigma$ Poisson errors show the measured profiles; curves show the best-fit NFW (solid), Einasto (dot-dashed), and power-law (dashed) models. The Einasto form provides the best description across mass and threshold luminosity (lowest BIC), and its shape parameter $\alpha_{\rm E}(M)$ and scale radius $r_{-2}(M)$ enter the one-halo term of the model 2PCF (Section~\ref{sec:radial}).}
    \label{fig:radial_profile}
\end{figure*} 

\begin{figure*}
    \centering
    \includegraphics[width=0.9\textwidth]{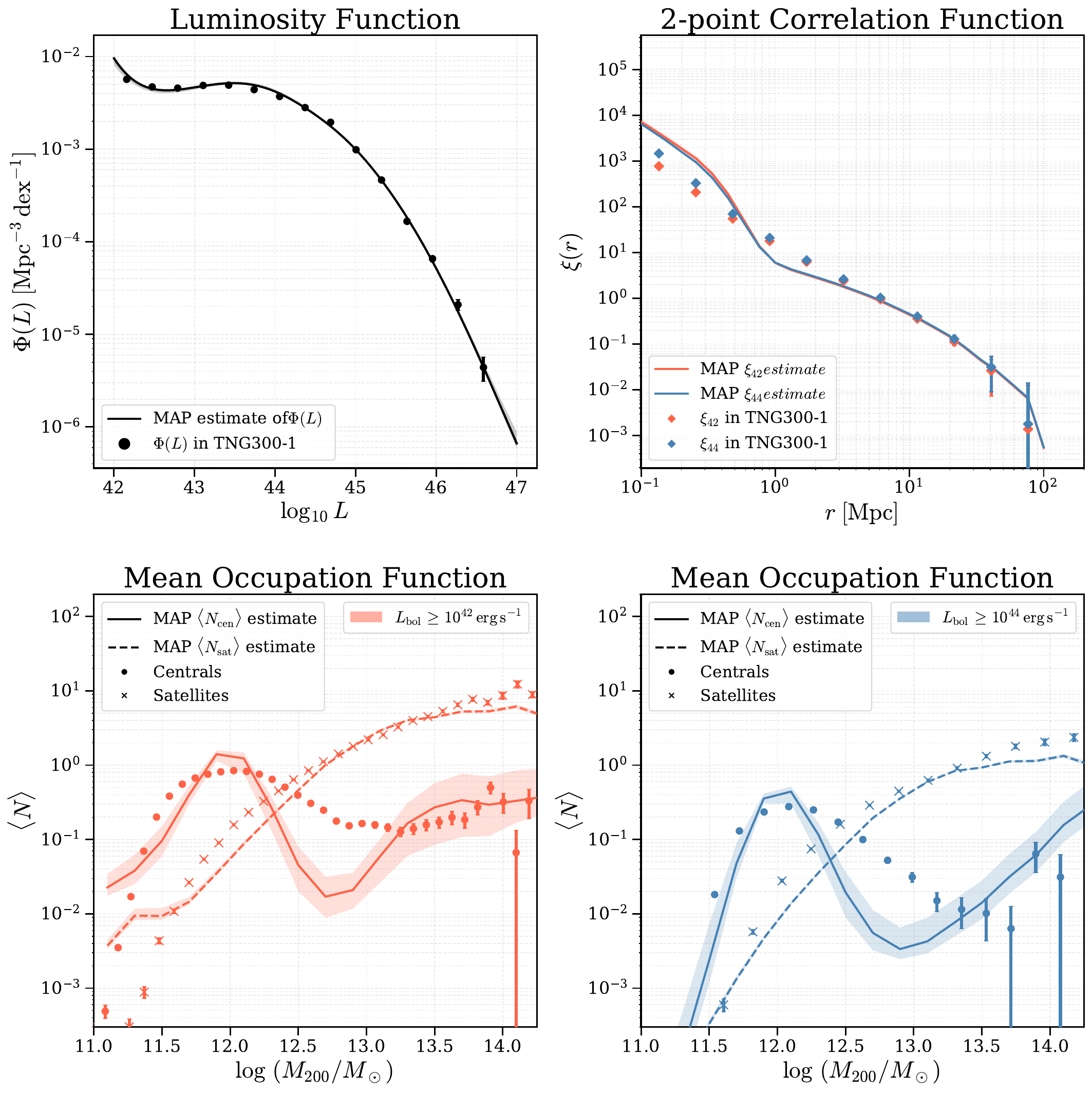}
    \caption{\textbf{Top Left :} Global Luminosity Function of Active Galactic Nuclei in TNG300-1. Black dot markers are directly calculated from simulation with $1\sigma$ poisson error bars. Solid line is the Luminosity Function generated using the MAP parameters from the MCMC analysis described in section \ref{sec:inference}. \textbf{Top Right :} Real space two point correlation function of Active Galactic Nuclei for two luminosity thresholds (red: $L_{\rm bol} > 10 ^{42} erg\,s^{-1}$ and blue: $L_{\rm bol} > 10 ^{44} erg\,s^{-1}$) in TNG300-1. Black dot markers are directly calculated from simulation with $1\sigma$ jackknife error bars. Solid lines are the 2PCFs generated using the MAP parameters from the MCMC analysis described in section \ref{sec:inference}. \textbf{Bottom Left :} Mean Occupation function of Active Galactic Nuclei with $L_{\rm bol} > 10 ^{42} erg\,s^{-1}$ in TNG300-1 generated through the best-fit CLFs that describe the luminosity function and the 2 PCF simultaneously. The data points show the exact measurement from TNG300-1. \textbf{Bottom Right :} Same as in left panel but now shown for Active Galactic Nuclei with $L_{\rm bol} > 10 ^{44} erg\,s^{-1}$. }
    \label{fig:clf_reconstruction}
\end{figure*}

The global AGN luminosity function (LF) is obtained by summing $\phi$ over all halo mass bins,
\begin{equation}\label{eqn:LF}
\Phi(L)
=
\sum_{k}
\phi(L \,|\, M_{\mathrm{h},k}) ,
\end{equation}

The mean occupation function (MOF), defined as the average number of AGN per halo above a luminosity threshold \(L_{\mathrm{min}}\), is computed directly from $\phi$ as

\begin{equation}\label{eqn:MOF}
\langle N_{\mathrm{AGN}}(M_{\mathrm{h}}) \rangle
=
\frac{V_{box}}{N_{\mathrm{h}}(M_{\mathrm{h}})}
\int_{L_{\mathrm{min}}}^{\infty}
\phi(L|M_{\mathrm{h}})\,
\mathrm{d}\log L .
\end{equation}

The real space two point correlation function (2PCF) can be decomposed into one-halo and two-halo contributions.
The one-halo term is \citep{Cooray2002}
\begin{equation}\label{eqn:xi_1h}
    \xi_{1h}(r) = \frac{1}{2\pi^2}\int dk\,k^2\,P_{1h}(k)\,\frac{\sin kr}{kr},
\end{equation}
where the one-halo power spectrum receives central--satellite and
satellite--satellite contributions,
\begin{equation}
    \begin{aligned}
    P_{1h}(k) = \frac{1}{\bar{n}^2}\int \frac{dn}{d\!\log M}\Bigl[
        &\langle N_{\rm cen} N_{\rm sat}\rangle\,u(k\mid M) \\
        &+ \langle N_{\rm sat}(N_{\rm sat}-1)\rangle\,u(k\mid M)^2\Bigr]\,
        d\!\log M.
    \end{aligned}
\end{equation}
Here $u(k\mid M)$ is the Fourier transform of the normalised satellite radial
profile (see Section~\ref{sec:radial}), truncated at $r_{200}$. We take centrals and satellites
to be independent, $\langle N_{\rm cen} N_{\rm sat}\rangle = \langle N_{\rm cen}
\rangle\langle N_{\rm sat}\rangle$, and satellites to be Poisson \citep{Chowdhary&Chatterjee2025} distributed,
$\langle N_{\rm sat}(N_{\rm sat}-1)\rangle = \langle N_{\rm sat}\rangle^2$.

The two-halo term is
\begin{equation}
    \xi_{\rm 2h}(r) = b_{\rm eff}^2\,\xi_{\rm lin}(r),
    \label{eq:xi_2h}
\end{equation}
with effective bias
\begin{equation}
    b_{\rm eff} = \frac{1}{\bar{n}_{agn}}
    \int \frac{dn}{d\!\log M}\,b(M)\,
    \bigl[\langle N_{c}\rangle + \langle N_{s}\rangle\bigr]\,
    d\!\log M,
    \label{eq:beff}
\end{equation}
where $b(M)$ is the \citet{Tinker2010} halo bias at the TNG300-1 Planck~2015
cosmology \citep{Planck16}, and $\xi_{\rm lin}(r)$ is the linear matter
correlation function computed with \textsc{camb} \citep{Lewis2000} at the relevant redshift.

The mean AGN number density is
\begin{equation}
\bar{n}_{agn} =
\int \frac{dn}{d\!\log M}
\Bigl[\langle N_{\rm c}\rangle(M) + \langle N_{\rm s}\rangle(M)\Bigr]\,
d\!\log M,
\label{eq:nbar}
\end{equation}
where $dn/d\!\log M$ is the halo mass function measured from the TNG300-1
catalog in bins of $\Delta\!\log M = 0.2\,\mathrm{dex}$, and the mean occupation
numbers are calculated using Equation \ref{eqn:MOF}, 
with luminosity threshold $L_{\rm min}$ and
$\bar{n}(M) \equiv (dn/d\!\log M)\,\Delta\!\log M / V_{\rm box}$ the halo number
density in each mass bin.

\subsection{Shape of the Conditional Luminosity Function}\label{sec:model}

We use AGNs in TNG300-1 to compute their CLF (Fig.\ \ref{fig:CLF}) in discrete
bins of halo mass and redshift, treating central and satellite galaxies
separately. Selecting an appropriate analytic form for the AGN CLF is not
trivial. AGN luminosities reflect instantaneous accretion rates and not
accumulated stellar mass. Their distributions are also shaped by feedback,
stochastic fueling, halo environment, and merger-driven events. For modeling
the shape of the CLF we test a combination of analytic models, given as follows.
\\
~~\\
{\bf (i) Schechter Function.}
A Schechter form models a power-law faint end with an exponential bright-end
cutoff:
\begin{equation}
\phi_{\mathrm{Sch}}(L) = \phi^* \left(\frac{L}{L^*}\right)^{\alpha}
\exp\left(-\frac{L}{L^*}\right),
\end{equation}
where $\phi^*$, $L^*$, and $\alpha$ denote the normalization, characteristic
luminosity, and faint-end slope, respectively.\\
~~\\
{\bf (ii) Lognormal Distribution.}
A single-peaked luminosity distribution, often associated with stochastic or
episodic accretion:
\begin{equation}
\phi_{\mathrm{LN}}(L) = \frac{\phi_{\mathrm{LN}}^*}{\sqrt{2\pi}\,\sigma}
\exp\left[-\frac{(\log L - \mu)^2}{2\sigma^2}\right],
\end{equation}
where $\mu$ and $\sigma$ are the logarithmic mean and width and
$\phi_{\mathrm{LN}}^*$ is the normalization.\\
~~\\
{\bf (iii) Combined.}
A two-component model allowing for the coexistence of continuous and peaked
populations:
\begin{equation}\label{eqn:combined}
\phi_{\mathrm{Combined}}(L) = \phi_{\mathrm{Sch}}(L) + \phi_{\mathrm{LN}}(L).
\end{equation}

Each model is independently fit to $\phi$ in
bins of $(M_h, z)$ using a Markov Chain Monte-Carlo (MCMC) procedure. The combined
Schechter$+$lognormal model is favoured for $\phi$ over a wide range
of halo masses and redshifts for both central and satellite populations, with
the lognormal component required to reproduce a bright-end excess relative to a
pure Schechter form. This excess is qualitatively consistent with short-lived,
high-accretion episodes seen in simulations and variability studies. To control parameter degeneracies we adopt a constrained form of the
two-component model, fixing the width and centre of the lognormal component and
tying its normalization to the Schechter amplitude:
$\sigma = 0.75$, $\mu = \log L^*$, $\phi_{\mathrm{LN}}^* = \phi^*$. Fixing the
width and centroid is motivated by the limited dynamic range of the bright end
in individual $(M_h,z)$ bins and is a purely phenomenological choice. 

\subsection{Mass dependence of the CLF parameters}
\label{sec:massmodel}

We model the mass dependence of the CLF parameters for central and satellite AGN. Throughout, $m \equiv \log_{10}(M_{200}/M_\odot)$, masses are in $M_\odot$, and luminosities in $\mathrm{erg\,s^{-1}}$. 

The central normalization is a Gaussian peak on a constant floor,
\begin{equation}
    \log_{10}\phi^*_{\mathrm{c}}(m)
    = A_{\phi}\exp\!\left[-\frac{(m - m_{\rm peak})^2}{2\,\sigma_\phi^2}\right]
      + D_{\phi},
    \label{eq:lps_cen}
\end{equation}
where the width is sampled as $\log_{10}\sigma_\phi$, and the floor $D_{\phi}$
allows massive halos to retain a small non-zero central AGN population.

The central characteristic luminosity is linear in halo mass,
\begin{equation}
    \log_{10}\bigl(L^{*}_{\mathrm{c}}\bigr)
    = \ell_0 + \ell_1\,(m - 12.5),
    \label{eq:lls_cen}
\end{equation}
where the intercept $\ell_0$ and slope $\ell_1$ are held fixed at the
values calibrated from the per-bin fits.

The central faint-end slope is a Gaussian component plus a pivoted linear
baseline,
\begin{equation}
    \alpha_{\mathrm{c}}(m)
    = A_\alpha \exp\!\left[-\frac{(m - m_\alpha)^2}{2\,\sigma_\alpha^2}\right]
      + \alpha_{\rm piv} + k_\alpha\,(m - 12.5),
    \label{eq:alpha_cen}
\end{equation}

The satellite normalization is a concave parabola in halo mass, parameterised
by its vertex,
\begin{equation}
    \log_{10}\phi^{*}_{\mathrm{s}}(m)
    = \phi_{\mathrm{peak}}^{\mathrm{s}}
      - c_\phi^{\mathrm{s}}\,\bigl(m - m_{\mathrm{peak}}^{\mathrm{s}}\bigr)^{2},
    \label{eq:lps_sat}
\end{equation}

Unlike centrals, the satellite characteristic luminosity is independent of halo mass,
\begin{equation}
    \log_{10}\bigl(L^*_{\mathrm{s}}\bigr)
    = \ell_{\mathrm{s}},
    \label{eq:lls_sat}
\end{equation}
with $\ell_{\mathrm{s}}$ held fixed. 

The satellite faint-end slope follows a hyperbolic saturation (Hill) function,
\begin{equation}
    \alpha_{\mathrm{s}}(m)
    = A_h\,\frac{\max(m - m_0,\,0)}{K + \max(m - m_0,\,0)}
      + D_\alpha,
    \label{eq:alpha_sat}
\end{equation}
so that for $m < m_0$ the slope is constant at $D_\alpha$ and above $m_0$ it
rises monotonically toward the asymptote $\alpha_\infty^{\mathrm{s}} \equiv A_h
+ D_\alpha$. The parameters are listed in Table \ref{tab:clf_parameters}.

\subsection{Redshift dependence of the CLF parameters}
\label{sec:zmodel}

The forms of Section~\ref{sec:massmodel} describe the halo-mass dependence of
the CLF parameters at fixed redshift. To obtain a description that is continuous
in cosmic time, we anchor these forms at $z=1$ and model the redshift dependence
of each parameter as a linear function of $\log_{10}(1+z)$ measured relative to
the anchor,
\begin{equation}
    \Delta x \equiv \log_{10}\left(\frac{1+z}{2}\right).
    \label{eq:dx}
\end{equation}
The dominant redshift trend of each parameter is smooth and nearly monotonic in
$\log_{10}(1+z)$ across the sampled range, and is well described by a linear
dependence. Moreover, the shape of the halo-mass dependence remains
comparatively stable with redshift while the characteristic luminosity scale
shifts (Section~\ref{sec:perbin}), so the redshift evolution is confined to a
subset of the parameters.

Only those parameters with a measurable redshift trend are allowed to evolve;
the remainder are fixed at their $z=1$ values. The central normalization
$\log_{10}\phi^*_{\rm c}(m)$ and faint-end slope $\alpha_{\rm c}(m)$ show no
significant redshift evolution (Section~\ref{sec:perbin}) and are held at the
$z=1$ forms of Eqs.~(\ref{eq:lps_cen}) and~(\ref{eq:alpha_cen}). The
characteristic luminosity of both populations and the satellite normalization
are considered redshift dependent.
\begin{figure*}
\centering
\includegraphics[width=\linewidth]{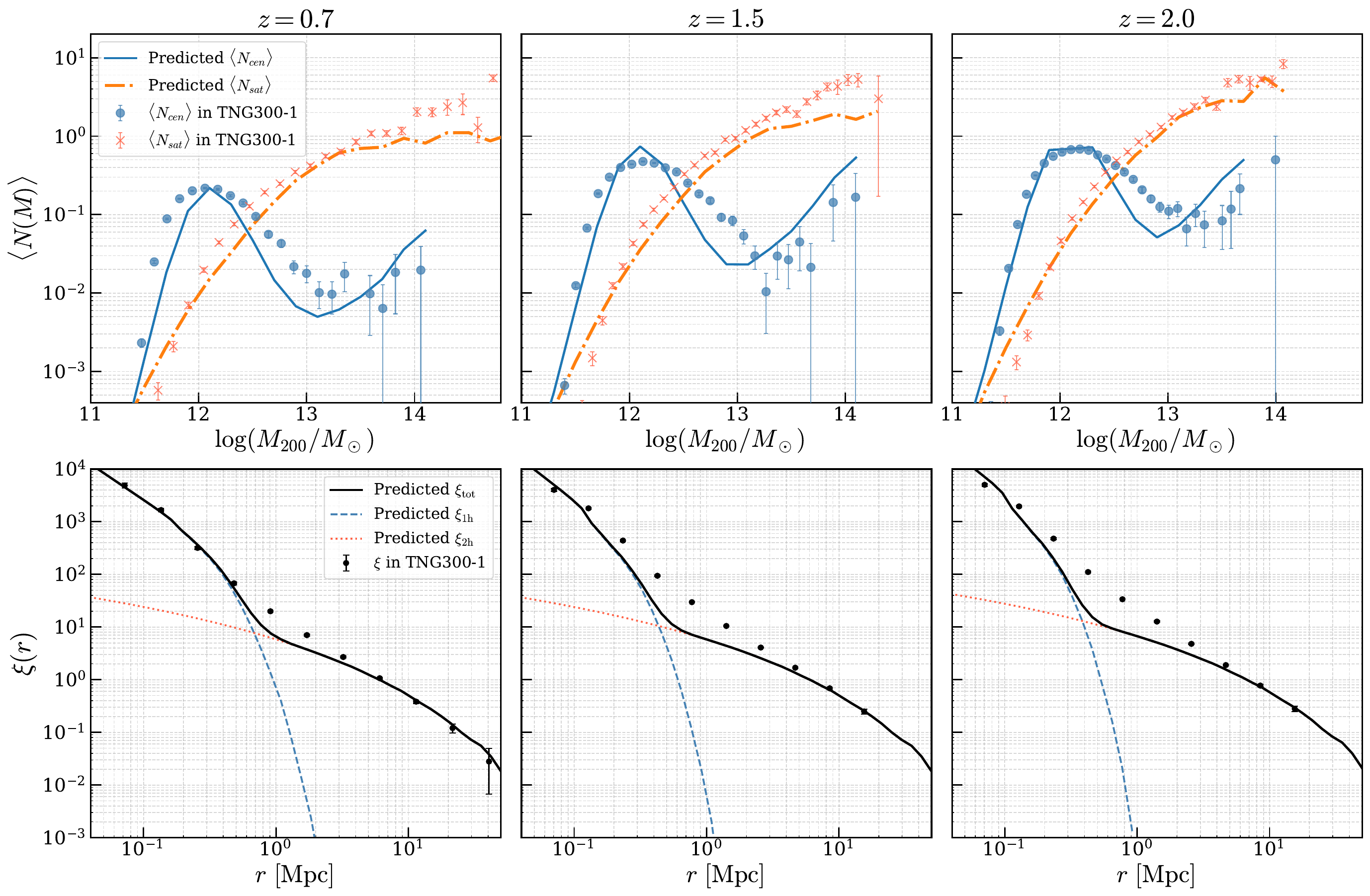}
\caption{Reconstruction of the mean occupation function (top panels) and
real-space two-point correlation function (bottom panels) from the analytic
mass--redshift parameterization of the CLF for
$\log_{10}(L_{\rm bol}/{\rm erg\,s^{-1}})\geq44$. The left, middle and right columns show
$z=0.7$, $z=1.5$, and $z=2.0$ respectively. Markers show direct measurements from
TNG300-1, while lines show the reconstruction obtained from the analytic CLF
model. In the MOF panels, circles and solid lines denote central AGN, while
crosses and dashed lines denote satellite AGN. The model reproduces the overall shape of the
occupation and the large-scale clustering. Residuals remain in the central occupation at 
$10^{12.5}$--$10^{13}\,M_\odot$ and in $\xi(r)$ at 0.5--3\,Mpc.}
\label{fig:mof_2pcf_reconstruction}
\end{figure*}
The central and satellite characteristic luminosities are modeled by a linear
evolution,
\begin{align}
    \log_{10} L^*_{\rm c}(m,z) &= \ell_0 + \ell_1\,(m-12.5)
        + \gamma^{\rm c}_L\,\Delta x, \\
    \log_{10} L^*_{\rm s}(z)   &= \ell_{\rm s}
        + \gamma^{\rm s}_L\,\Delta x,
    \label{eq:lstar_z}
\end{align}
with $\gamma^{\rm c}_L,\,\gamma^{\rm s}_L>0$, so that $L^*$ decreases towards low
redshift for both populations, consistent with the AGN downsizing discussed in
Section~\ref{sec:perbin}. The satellite faint-end slope shows no significant
redshift evolution over the calibrated range and is held fixed at its $z=1$ Hill
form of Eq.~(\ref{eq:alpha_sat}), so that
$\alpha_{\rm s}(m,z) = \alpha_{\rm s}(m)$.

For the satellite normalization the halo-mass dependence of $\log_{10}\phi^*_{\rm s}$ evolves
with redshift. We model the coefficient of the mass quadratic vary linearly with
$\Delta x$. Writing the normalization as a quadratic in $\tilde m \equiv m - 12$,
\begin{equation}
    \log_{10}\phi^*_{\rm s}(m,z)
        = \sum_{n=0}^{2}\bigl(p_n + q_n\,\Delta x\bigr)\,\tilde m^{\,n},
    \label{eq:lps_sat_z}
\end{equation}
so that the amplitude, curvature, and peak location of the satellite
normalization all shift with redshift; at $z=1$ ($\Delta x = 0$) this reduces to
Eq.~(\ref{eq:lps_sat}). This mass-dependent evolution is required to reproduce
the growth of the satellite population towards $z\sim1$ and its subsequent
stabilization towards lower redshift (Section~\ref{sec:perbin}).

The numerical evolution coefficients ($\gamma^{\rm c}_L$, $\gamma^{\rm s}_L$,
and $q_{0,1,2}$) are calibrated from the per-bin parameter fits across snapshots 
$z=1,1.5,2,3$. Fig.~\ref{fig:mof_2pcf_reconstruction} evaluates the $(M_{\rm h},z)$ model of Section~\ref{sec:zmodel}, which is anchored at $z=1$, directly at $z=0.7$, 1.5 and 2. The recovered occupation and clustering agree with the overall shape of the occupation and the large-scale clustering, but under-predict the central occupation in $10^{12.5}$--$10^{13}\,M_\odot$ halos and $\xi(r)$ at 0.5--3 Mpc.

We adopt these analytic forms as our fiducial parameter model because they are
interpretable, admit controlled extrapolation beyond the calibrated redshift
range, and make explicit the physical trends discussed in
Section~\ref{sec:perbin}. In Appendix~\ref{app:gbr} we show that a
non-parametric gradient-boosted regression trained on the same per-bin fits
reproduces the observables equally well, confirming that the analytic
parametrization does not discard significant structure in the
$(M_{\mathrm{h}},z)$ dependence of the CLF.

\begin{table*}
\centering
\caption{Parameters of the halo-mass and redshift dependence of the central and
satellite AGN CLFs. Here $m \equiv \log_{10}(M_{200}/M_\odot)$,
$m_{\rm piv}=12.5$ and $\Delta x \equiv \log_{10}[(1+z)/2]$. Free parameters
are the medians and 16th--84th percentile ranges of the posterior of the joint
LF--2PCF fit at $z=1$ (Section~\ref{sec:inference}). The satellite parameters
have Gaussian priors set by the per-bin fits, which dominate their posteriors.
Parameters marked fixed are held at the values calibrated from the
per-bin fits. The redshift-evolution parameters are calibrated from the per-bin
fits at $z=1$, 1.5, 2 and 3 (Section~\ref{sec:zmodel}). In all bins the
lognormal component has $\sigma=0.75$, $\mu=\log_{10}L^*$ and
$\phi^*_{\rm LN}=\phi^*$ (Section~\ref{sec:model}).}
\label{tab:clf_parameters}
\begin{tabular}{llc}
\hline
Parameter & Description & Value \\
\hline
\multicolumn{3}{l}{\textit{Central CLF}} \\
\hline
$A_{\phi}$ & Amplitude of the normalization peak & $3.84^{+0.28}_{-0.27}$ \\
$m_{\rm peak}$ & Halo mass at the peak of $\phi_{\rm c}^{*}$ & $11.945^{+0.042}_{-0.041}$ \\
$\sigma_{\phi}$ & Width of the normalization peak (dex) & $0.43^{+0.06}_{-0.06}$ \\
$D_{\phi}$ & High-mass floor of $\log_{10}\phi_{\rm c}^{*}$ & $-6.59^{+0.28}_{-0.29}$ \\
$\ell_{0}$ & $\log_{10}L_{\rm c}^{*}$ at $m=m_{\rm piv}$ & 44.18 (fixed) \\
$\ell_{1}$ & Halo-mass slope of $\log_{10}L_{\rm c}^{*}$ & 0.708 (fixed) \\
$A_{\alpha}$ & Amplitude of the Gaussian component of $\alpha_{\rm c}$ & 3.52 (fixed) \\
$m_{\alpha}$ & Halo mass at the peak of the Gaussian component & 11.99 (fixed) \\
$\sigma_{\alpha}$ & Width of the Gaussian component (dex) & 0.685 (fixed) \\
$\alpha_{\rm piv}$ & Faint-end slope baseline at $m=m_{\rm piv}$ & $-2.38^{+0.17}_{-0.15}$ \\
$k_{\alpha}$ & Halo-mass slope of the baseline of $\alpha_{\rm c}$ & $1.43^{+0.11}_{-0.11}$ \\
\hline
\multicolumn{3}{l}{\textit{Satellite CLF}} \\
\hline
$\phi_{\rm peak}^{\rm s}$ & Peak value of $\log_{10}\phi_{\rm s}^{*}$ & $-3.853^{+0.007}_{-0.007}$ \\
$m_{\rm peak}^{\rm s}$ & Halo mass at the peak of $\phi_{\rm s}^{*}$ & $12.887^{+0.011}_{-0.011}$ \\
$c_{\phi}^{\rm s}$ & Curvature of $\log_{10}\phi_{\rm s}^{*}$ & $0.831^{+0.014}_{-0.014}$ \\
$\ell_{\rm s}$ & $\log_{10}L_{\rm s}^{*}$ & 43.77 (fixed) \\
$D_{\alpha}$ & Low-mass value of $\alpha_{\rm s}$ & $-1.673$ (fixed) \\
$\alpha_{\infty}^{\rm s}$ & High-mass asymptote of $\alpha_{\rm s}$, $A_h+D_\alpha$ & $0.095^{+0.018}_{-0.018}$ \\
$m_{0}^{\rm s}$ & Halo mass of the Hill-function onset & $11.406^{+0.017}_{-0.018}$ \\
$\log_{10}K^{\rm s}$ & Saturation scale of the Hill function & $-0.753^{+0.034}_{-0.034}$ \\
\hline
\multicolumn{3}{l}{\textit{Redshift evolution}} \\
\hline
$\gamma^{\rm c}_{L}$ & Redshift slope of $\log_{10}L_{\rm c}^{*}$ & 4.86 \\
$\gamma^{\rm s}_{L}$ & Redshift slope of $\log_{10}L_{\rm s}^{*}$ & 3.71 \\
$q_{0},\,q_{1},\,q_{2}$ & Redshift slopes of the coefficients of $\log_{10}\phi_{\rm s}^{*}$ & $-0.477,\,-0.209,\,-0.958$ \\
\hline
\end{tabular}
\end{table*}

\subsection{Modeling the Radial Distribution of AGN}
\label{sec:radial}

The one-halo term of the correlation function (Equation~\ref{eqn:xi_1h})
requires the radial distribution of satellite AGN within their host halos. We
measure this directly from TNG300-1 at $z=1$ by computing, for every satellite
AGN, its distance from the center of its host halo in units of the host virial
radius, $r/R_{200}$, using periodic boundary conditions. Satellites are stacked
in host halo mass bins of one decade in width over
$10^{10} \le M_{200}/M_\odot \le 10^{15}$, and the stacked counts are converted
to a number-density profile normalised per host halo in the bin. To each stacked profile we fit three analytic forms --- an NFW profile
\citep{Navarro1997}, a power law, and an Einasto profile \citep{Baes22},
\begin{equation}
    \rho(r\mid M) \propto \exp\!\left\{-\frac{2}{\alpha_{\rm E}}
    \left[\left(\frac{r}{r_{-2}}\right)^{\alpha_{\rm E}}-1\right]\right\},
    \label{eq:einasto}
\end{equation}
where $\alpha_{\rm E}$ sets the profile shape and $r_{-2}$ is the radius at
which the logarithmic slope equals $-2$. Model preference is assessed by the
Bayesian information criterion (BIC). The Einasto form is preferred in every
mass and luminosity bin. We tabulate the best-fit $\alpha_{\rm E}(M)$ and $r_{-2}(M)/R_{200}$ at the
bin centers and, in the forward model, interpolate them linearly in $\log M$
between these nodes, holding them constant outside the fitted range. In the
highest-mass bin the shape parameter $\alpha_{\rm E}$ reaches the fit boundary
($\alpha_{\rm E}=1$) and is not well constrained by the $\sim$50 halos there.
We therefore hold $\alpha_{\rm E}$ constant above $\log M_{200} = 13.5$ while
retaining the well-measured $r_{-2}/R_{200}$. 

We repeat this measurement at $z=0.1$, 0.7, 1.5 and 2 (Appendix~\ref{app:onehalo}). For both NFW and Einasto profiles at $0.7\le z\le2$ the profiles in $r/R_{200}$ are nearly independent of redshift in $10^{12}$--$10^{13}\,M_\odot$ halos and evolve mildly at higher masses. Using the $z=1$ profiles at all redshifts instead of those measured at each redshift changes the predicted $\xi(r)$ by $\le0.03$\,dex, except $\sim0.08$\,dex below 0.5\,Mpc at $z=2$.

\section{Results}
\subsection{CLF Mass and Redshift Evolution}
\label{sec:perbin}
In Fig.~\ref{fig:CLF} we show the CLFs calculated for four representative halo
mass bins and redshift slices considered in this work. The CLF evolves
distinctly for central and satellite AGN populations as a function of both halo
mass and redshift. In Fig.~\ref{fig:clf_parameter_evolution} we plot the best-fit
parameters for both centrals and satellites as a function of halo mass at the four representative redshifts.
The normalization $\phi^*$ of the central component shows a well-defined peak at
$\log M_h \approx 11.5$--$12.0$ across all redshifts considered, suggesting that
AGN activity in central galaxies is most efficient within halos of this
characteristic mass range. Beyond this regime, the normalization rapidly
declines, consistent with the suppression of luminous AGN in group and cluster
environments. For satellites, $\phi^*$ increases steadily up to $z\sim 1$, after
which it stabilizes, displaying a broader distribution over halo mass. This
trend reflects the growing contribution of satellite AGN in intermediate-mass
halos during the peak epoch of black hole accretion activity, followed by a
saturation at lower redshifts once AGN fueling in dense environments becomes
inefficient.
The characteristic luminosity $L^*$, corresponding to the knee of the Schechter
component, systematically decreases with decreasing redshift for both centrals
and satellites, indicating that typical AGN luminosities shift toward lower
values at later cosmic epochs.
The faint-end slope $\alpha$ of the central component shows no significant
redshift evolution but exhibits a mild dependence on halo mass, flattening
toward higher masses. In contrast, the satellite faint-end slope
$\alpha_{\rm sat}$ rises with halo mass and saturates beyond $\log M_h\sim12$
(Eq.~\ref{eq:alpha_sat}), while showing no significant redshift evolution. This
weak redshift dependence suggests that the luminosity distribution of satellite
AGN is primarily governed by local environmental processes and not a global cosmic evolution. Our model parameters are described in Table \ref{tab:clf_parameters}.

\subsection{Radial Distribution of Satellite AGN}
\label{sec:radial_results}

Figure~\ref{fig:radial_profile} shows the stacked radial profiles of satellite
AGN and their best-fit models at two luminosity thresholds. The Einasto profile
provides a good description across the full mass and threshold range, with
reduced $\chi^2 \approx 0.6$--$3.9$ (Table~\ref{tab:radial}); the NFW form is
systematically disfavoured by BIC in every bin.
The satellite concentration $c \equiv R_{200}/r_{-2}$ decreases monotonically
with host halo mass: from $c \approx 3.6$ in ${\sim}\!10^{11.5}\,M_\odot$
halos to $c \approx 1.4$ at ${\sim}\!10^{14.5}\,M_\odot$ for the
$L > 10^{42}\,\mathrm{erg\,s^{-1}}$ sample, and from $c \approx 4.7$ to
$c \approx 1.8$ for $L > 10^{44}\,\mathrm{erg\,s^{-1}}$. Satellite AGN are
thus more centrally concentrated in lower-mass hosts compared to the more massive halos. 
The Einasto shape parameter $\alpha_{\rm E}$ lies in
the range $\sim\!0.5$--$0.7$ across the well-constrained mass bins, with no
strong mass trend; the boundary value $\alpha_{\rm E} = 1$ in the highest-mass
bin reflects the limited statistics there rather than a physical characteristic. 
The radial profiles alone cannot explain why this mass dependence exists. Several factors may contribute. Satellites on orbits that pass close to the halo center may be preferentially depleted over time. Variations in assembly history and AGN activity can also play a role. At fixed halo mass, more luminous satellites are $\sim 20$--$30\%$ more concentrated 
than their fainter counterparts (Table~\ref{tab:radial}), indicating a modest enhancement of luminous AGN toward the inner halo. This difference may reflect luminosity-dependent satellite orbital histories, survival, or AGN activity and can be characterized through small scale AGN clustering.

\begin{table}
\centering
\caption{Best-fit Einasto profile parameters for satellite AGN in TNG300-1 at
$z=1$, in bins of host halo mass and for two luminosity thresholds.
$c \equiv R_{200}/r_{-2}$ is the concentration; $\alpha_{\rm E}$ is the Einasto
shape parameter; $\chi^2_\nu$ is the reduced $\chi^2$. Values marked $^\dagger$
are pegged at the fit boundary and held fixed above $\log M_{200} = 13.5$ in
the forward model.}
\label{tab:radial}
\begin{tabular}{crrrccc}
\hline
$\log M_{200}$ & $N_{\rm halo}$ & $N_{\rm sat}$ & $c$ & $\alpha_{\rm E}$ &
$\chi^2_\nu$ & Best (BIC) \\
\hline
\multicolumn{7}{c}{$L_{\rm bol} > 10^{42}\,\mathrm{erg\,s^{-1}}$} \\
\hline
$11$--$12$ & 285\,915 & 1\,098  & 3.57 & 0.635                & 1.87 & Einasto \\
$12$--$13$ &  36\,238 & 11\,131 & 2.76 & 0.671                & 3.93 & Einasto \\
$13$--$14$ &   2\,283 & 5\,164  & 1.82 & 0.540                & 1.63 & Einasto \\
$14$--$15$ &      50  &    299  & 1.37 & $1.000^{\dagger}$     & 0.64 & Einasto \\
\hline
\multicolumn{7}{c}{$L_{\rm bol} > 10^{44}\,\mathrm{erg\,s^{-1}}$} \\
\hline
$11$--$12$ & 285\,915 &     60  & 4.65 & 0.634                & 1.05 & Einasto \\
$12$--$13$ &  36\,238 & 2\,828  & 3.33 & 0.622                & 1.14 & Einasto \\
$13$--$14$ &   2\,283 & 1\,332  & 2.24 & 0.514                & 0.95 & Einasto \\
$14$--$15$ &      50  &     79  & 1.82 & $1.000^{\dagger}$     & 2.12 & Einasto \\
\hline
\end{tabular}
\end{table}

\subsection{Forward Modeling and Observable Constraints}
\label{sec:inference}
The CLF provides a luminosity-resolved description of the AGN--halo connection, while the LF and real-space 2PCF constrain complementary projections of this connection. The LF constrains the global abundance and luminosity distribution of AGN, whereas the large-scale 2PCF primarily constrains their effective halo bias. Because the detailed halo-mass dependence enters the two-halo term through this effective bias, distinct halo occupations can produce similar large-scale clustering amplitudes. The large-scale 2PCF therefore constrains the typical halo environments of AGN without uniquely determining their central and satellite occupations. At smaller separations, the one-halo term introduces additional dependence on central--satellite and satellite--satellite pair statistics and on the spatial distribution of satellites. In principle, these scales can therefore provide information about the satellite component that is inaccessible to the LF and large-scale clustering alone. In the present analysis, the one-halo contribution is evaluated using simulation-calibrated satellite statistics and radial profiles. We therefore treat the small-scale 2PCF primarily as a consistency test of the adopted one-halo prescription rather than as an independent observational constraint on the satellite CLF.

We simultaneously fit the global LF and 2PCF using Markov Chain Monte Carlo
(MCMC). The joint log-likelihood is
\begin{equation}
\ln\mathcal{L}(\boldsymbol{\theta})
=
\ln\mathcal{L}_{\rm LF}(\boldsymbol{\theta})
+
\ln\mathcal{L}_{\rm 2PCF}(\boldsymbol{\theta}),
\label{eq:joint_lnL}
\end{equation}
where $\boldsymbol{\theta}$ denotes the parameters describing the
mass-dependent central and satellite CLFs. We compare the model and simulation measurements in log-space for both
observables, given the dynamic range of $\Phi(L)$ and $\xi(r)$. The LF
likelihood is
\begin{equation}
\ln\mathcal{L}_{\rm LF}
=
-\frac{1}{2}
\sum_{i=1}^{N_{\rm LF}}
\left[
\frac{
\log_{10}\Phi_{\rm pred}(L_i)
-
\log_{10}\Phi_{\rm obs}(L_i)
}{
\sigma_{\log,i}
}
\right]^2 ,
\label{eq:lnL_lf}
\end{equation}
with
\begin{equation}
\sigma_{\log,i}
=
\sqrt{
\left(
\frac{\sigma_{\Phi,i}}
{\Phi_{\rm obs,i}\ln 10}
\right)^2
+
\sigma_{\rm floor}^2
},
\label{eq:sigma_log}
\end{equation}
where $\sigma_{\Phi,i}$ denotes the Poisson uncertainty and
$\sigma_{\rm floor}=0.05$ dex is an adopted model-error floor. The value was chosen to keep 
$\chi^2_{LF}/N_{LF}\,\sim 1$ later verified by making $\sigma_{\rm floor}$ a free parameter.
This floor accounts for the inability of the smooth parametric CLF to reproduce the
simulation LF to Poisson precision. We use $N_{\rm LF}=15$ luminosity bins
spanning  $42\leq\log(L/\mathrm{erg\,s^{-1}})\leq46$. The 2PCF likelihood is
\begin{equation}
\ln\mathcal{L}_{\rm 2PCF}
=
-\frac{1}{2}
\boldsymbol{\Delta}^{\top}
\mathbf{C}^{-1}
\boldsymbol{\Delta},
\qquad
\Delta_j
=
\ln\xi_{\rm pred}(r_j)
-
\ln\xi_{\rm obs}(r_j),
\label{eq:lnL_xi}
\end{equation}
where $\mathbf{C}$ is the covariance matrix estimated by jackknife resampling over $5^3=125$ cubic subvolumes of the simulation box. We use $N_{\rm 2PCF}=11$ separation bins over $0.1\leq r/\mathrm{Mpc}\leq100$.

We sample the posterior of the CLF parameters using the affine-invariant
ensemble sampler \textsc{emcee} \citep{Foreman-Mackey2013}. The maximum
a-posteriori model is then used to reconstruct the LF and 2PCF (Figure \ref{fig:clf_reconstruction}). As an
independent diagnostic, we also calculate the mean occupation function (MOF)
from the inferred CLF with a luminosity cut of $L_{\rm cut}=10^{42}\,\mathrm{erg\,s^{-1}}$ and compare it with the directly
measured MOF from TNG300-1 \citep{Chowdhary&Chatterjee2025}. Since the MOF is not included in the likelihood,
this comparison tests whether the information encoded in the LF and clustering is sufficient to recover the corresponding luminosity-threshold occupation within the adopted CLF parametrization. We additionally evaluate the inferred CLF at $L_{\rm bol}\geq10^{44}\,\mathrm{erg\,s^{-1}}$ to test the occupation and clustering of a substantially brighter AGN population. 

As a validation of the redshift extension of our CLF model, Fig.~\ref{fig:mof_2pcf_reconstruction} compares predictions of our best fit model obtained with direct measurements at $z=0.7$, $z=1.5$ and $z=2.0$. We use the model CLF to predict both the luminosity-threshold MOF and the real-space 2PCF for $L_{\rm bol}\geq10^{44}\,\mathrm{erg\,s^{-1}}$. The model reproduces the non-monotonic shape of the central occupation, the satellite occupation and the large-scale clustering at all three redshifts, but under-predicts the central occupation at $10^{12.5}$--$10^{13}\,M_\odot$ and $\xi(r)$ at 0.5--3\,Mpc. We emphasize that we restrict our formalism in the intermediate redshift range to account for the strong departure of the AGN occupation from a monotonic function as the AGN-halo connection becomes substantially more complex in this redshift range \citep{Chowdhary&Chatterjee2025}. At intermediate redshifts, AGN activity and the evolving interplay between gas supply, star formation, black-hole growth, and feedback can produce a non-monotonic dependence of AGN activity on halo mass. At higher redshift we find the AGN occupation to be mimicking the galaxy HOD and hence a 5 parameter model can well describe the AGN-halo connection.

\section{Discussion}
\label{sec:discussion}

As discussed, the large scale environments of quasars/AGN have been studied over cosmic times using a multitude of observables. Although different observables are robust in their own right, they recover specific features of the full AGN-halo relationship. In this work, we show that a combination of an optimum set of observables are essential in understanding the full AGN-galaxy-halo connection from a physical standpoint. In our approach, we utilize the CLF for developing an analytic formalism to extract the large scale environments of quasars/AGN. The CLF is particularly important for AGN, whose luminosities trace the instantaneous accretion state of supermassive black holes rather than a time-integrated property of their host galaxies. Our results show that the CLF contains systematic dependencies on halo mass, luminosity, central/satellite status, redshift, and these dependencies have distinct physical interpretations within the halo--AGN connection.

\subsection{Halo-mass dependence of the AGN CLF}
The central CLF exhibits a pronounced non-monotonic dependence on halo mass, with its normalization peaking at $\log(M_{\rm h}/M_\odot)\sim11.5$--$12$ and declining towards higher masses. This behaviour is consistent with the central occupation measured in our previous HOD analysis \citep{Chowdhary&Chatterjee2025}, but the CLF shows that the suppression extends across the luminosity distribution rather than affecting only the integrated occupation. The power-law component $\alpha$ also shows a peak at a similar halo mass scale. The AGN activity is most efficiently sustained in an intermediate halo-mass regime, where black-hole fueling remains efficient while the halo has accumulated a substantial gas reservoir. At higher halo masses, the declining CLF reflects the reduced availability of cold gas due to efficient feedback and shock heating of the gas in cluster scale halos \citep{Richardsonetal13}. Within the IllustrisTNG model, this mass scale coincides with the transition to kinetic-mode feedback and reduced black-hole fueling in massive, hot halos \citep{weinberger17a,Weinberger2018}. It is also suggestive that previous studies of quasars find preferential activity around a similar host halo mass scale of $\log(M_{\rm h}/M_\odot)\sim 12$ over a broad redshift range \citep{Richardsonetal12, hickoxetal09, a&h11, alexanderetal25}. 

The overall halo-mass dependence remains broadly similar across the redshift range studied, while the characteristic luminosity $L_\star$ evolves substantially, decreasing towards lower redshift, similar to what has been observed in previous studies \citep{karchowdhuryetal20, chatterjeeetal12}. This evolution may reflect the changing efficiency and availability of gas for black-hole accretion as the cosmic gas supply declines towards late times. The relative stability of the halo-mass dependence, together with the strong evolution in $L_\star$, therefore suggests that redshift evolution primarily changes the typical luminosity of AGN activity rather than fundamentally shifting the halo-mass scale at which AGN fueling is most efficient.

\subsection{The luminosity distribution and the bright-end excess}

The measured CLFs are not adequately described by a single Schechter or
lognormal function over the full luminosity range. A pure
Schechter form systematically underpredicts the abundance of the brightest
AGN, whereas the combined Schechter+lognormal model provides a substantially
better description across a wide range of halo masses and redshifts. The additional component may qualitatively be associated with a population
of short-lived, high-accretion episodes, such as those produced by stochastic fueling or merger-driven activity. The fixed width and centroid of the lognormal component in our adopted parametrization are regularization choices due to the limited dynamic range of individual $(M_{\rm h},z)$ bins. While the lognormal component represents a high accretion rate black holes in halos, the CLF alone cannot
establish a one-to-one correspondence between the lognormal component and a specific fueling mechanism. 

\subsection{Distinct central and satellite populations}

The central and satellite CLFs exhibit qualitatively different dependencies on host halo mass. For central AGN, the characteristic luminosity increases
approximately linearly with halo mass, whereas the characteristic luminosity of satellite AGN is nearly independent of the mass of the host halo. This
difference suggests that central AGN luminosities retain a stronger connection to the global halo potential and its associated gas supply, whereas satellite AGN are more strongly affected by processes operating on the subhalo and galaxy scales. For satellite AGN, processes such as gas stripping, the availability of cold gas, and the evolutionary history of the satellite galaxy play important roles. The weaker dependence of satellite luminosity on host halo mass is consistent with the expectation that the instantaneous accretion
state of a satellite black hole depends on the gas reservoir and evolutionary state of the individual satellite and not necessarily the properties of the host halo. Previously \citet{chatterjeeetal12} noted that even for central AGNs, the peak, rather than the instantaneous luminosity, is a better indicator of their host halo properties.  

\subsection{Redshift evolution of the AGN CLF}

The redshift evolution of the CLF is driven primarily by the characteristic
luminosity scale rather than by strong changes in its overall shape. For both
central and satellite AGN, $L_\star$ decreases towards lower redshift,
whereas the faint-end slopes show comparatively weaker evolution. This
behaviour is consistent with the broader picture of AGN downsizing, in which
the characteristic luminosity of active black holes decreases towards late
cosmic times. At the same time, the characteristic halo-mass dependence of the central CLF remains broadly similar across the redshift range studied. The combination of
a relatively stable halo-mass dependence with an evolving luminosity scale
suggests that the growth of the AGN population is governed by two partially
separable effects: the halo environment determines where AGN activity is
most efficiently hosted, while the typical luminosity of individual accretion episodes evolves substantially with cosmic time. The similar evolution of $L_\star$ for central and satellite AGN may reflect
the overall decline in black-hole accretion activity towards late times,
whereas their different halo-mass dependences indicate that the environments
of the two populations continue to regulate their luminosity distributions
in distinct ways. The validation shown in Fig.~\ref{fig:mof_2pcf_reconstruction} shows that this simple redshift prescription captures the shape of the occupation and the large-scale clustering at other redshifts. The test suggests that the dominant redshift evolution can be captured by a small number of evolving CLF parameters, with the assumption that the functional form of the halo-mass dependence remains stable.

\subsection{Satellite spatial structure and the one-halo regime}

The satellite radial distribution provides additional information for modeling the one-halo contribution to AGN clustering. Satellite AGN are better described by an Einasto profile than by an NFW profile over the host-halo mass and luminosity ranges considered. The fitted concentration varies systematically with host halo mass, and more luminous satellite AGN are modestly more concentrated at fixed host halo mass. These results indicate that satellite AGN do not simply trace a universal dark-matter profile within their host halos. Previously it was reported in other studies that the radial distribution of AGN in halos follow a power-law distribution \citep[e.g.,][]{degrafetal11b, chatterjeeetal12, chatterjeeetal13} or an NFW with a high concentration parameter \citep[e.g.,][]{l&m07, martinietal07, nath08}. 
 
 The radial distribution may encode information about the evolutionary history of satellite galaxies, including the effects of environmental processing, gas stripping, and orbital evolution. More importantly for the AGN-halo connection, the radial distribution
provides precisely the additional information needed to distinguish
satellite models that are nearly degenerate in their large-scale bias. A
measurement of small-scale AGN clustering, particularly when combined with
luminosity-dependent samples, can therefore constrain aspects of the
satellite population that cannot be recovered from the luminosity function
and large-scale clustering alone.

\subsection{Connecting AGN luminosity, halo mass, and clustering}

The joint LF--2PCF analysis shows that complementary observables can recover important features of the underlying CLF that are not uniquely encoded in clustering alone. Within the adopted parametrization, the combination of the global LF and large-scale clustering recovers the non-monotonic halo-mass dependence of the central population, including its peak near $M_{\rm h}\sim10^{12}\,M_\odot$. Figure~\ref{fig:clf_reconstruction} provides an additional consistency test: the inferred CLF reproduces the non-monotonic shape of the central MOF, including its peak and decline, and the satellite MOF at both thresholds, although it under-predicts the central occupation in $10^{12.5}$--$10^{13}\,M_\odot$ halos even though the threshold MOF is not included in the likelihood. This indicates that the inferred luminosity dependence contains sufficient information to predict the halo occupation of a substantially brighter AGN population. Our results indicate that recovering the luminosity-resolved AGN-halo connection requires observables that constrain different aspects of the underlying distribution. In addition to the LF and clustering considered here, galaxy-AGN cross-correlations, and galaxy--AGN lensing can provide complementary constraints on host halo masses and the central-satellite decomposition. Combining these measurements with luminosity-dependent clustering would therefore provide a more complete observational route to constraining the AGN CLF.

\subsection{Dependence on halo properties beyond mass}
\label{sec:assembly}

Our choice of CLF parametrization depends on halo mass and redshift alone. 
Black-hole accretion can also depend on assembly history of the halo \citep{Gao2005,Wechsler2006}. We test this at $z=1$, by characterising each halo 
by two secondary properties, namely halo concentration and large-scale environment (see Appendix~\ref{app:assembly}). At fixed mass, the AGN population depends on concentration but only weakly on
environment. Low-concentration halos host 3-5 times more satellite AGN at
$10^{11.5}$-$10^{12.5}\,M_\odot$, with an unchanged satellite luminosity
distribution. For central AGN, the peak of the occupation shifts to lower mass
in high-concentration halos, while the non-monotonic shape of the central
occupation is preserved. Environment changes the satellite occupation by
$\lesssim0.2$\,dex and leaves the central occupation unchanged. To quantify the effect on the clustering, we shuffled the AGN populations among
halos of the same mass \citep{Croton2007}, which preserves the CLF, MOF and
one-halo pairs but removes any dependence on halo properties other than mass.
The shuffled $\xi(r)$ is lower by 5--14 per cent at 0.9--20\,Mpc and unchanged
below 0.5\,Mpc. This is much smaller than the residuals of the
forward model in Figs.~\ref{fig:clf_reconstruction}
and~\ref{fig:mof_2pcf_reconstruction}, so a CLF that depends on halo mass and
redshift alone is adequate at the precision of this work, although the AGN
population does depend on halo assembly at fixed mass.

\subsection{Limitations and observational implications}
\label{sec:limitations}

The results provide a promising basis for connecting the simulated AGN--halo relation to observations. The CLF is calibrated on TNG300-1, so its quantitative predictions depend on the adopted black-hole accretion and feedback model. Nevertheless, comparison with SIMBA indicates that the broad structure of the CLF is qualitatively robust, while its normalization and characteristic luminosity remain sensitive to the underlying galaxy-formation model. This suggests that the analytic framework provides a useful starting point for testing these trends across different simulations and observational datasets. The forward-modeling analysis is designed as an internal consistency test, since the CLF and mock observables are derived from the same simulation. Within this controlled setting, the recovery of the non-monotonic central CLF demonstrates that the luminosity function and clustering contain sufficient information to recover its principal halo-mass dependence within the adopted parametrization. The model does not reproduce all features of the simulation within their uncertainties: it under-predicts the central occupation in $10^{12.5}$--$10^{13}\,M_\odot$ halos and $\xi(r)$ at 0.5--3\,Mpc (Figs.~\ref{fig:clf_reconstruction} and~\ref{fig:mof_2pcf_reconstruction}). Freeing the parameters held fixed in the joint fit does not improve the fit. The finite volume mainly limits the precision for the rarest AGN and most massive halos, while the satellite sector motivates more detailed modeling of one-halo statistics and radial structure.

Extending the framework to include observational selection effects, and luminosity-dependent small-scale clustering will be important for testing whether the physical trends identified here can be recovered from current and forthcoming AGN surveys. However, to truly translate this formalism to real observations, we need to consider observational effects such as obscuration, unresolved variability, or temporal sampling of AGN activity \citep{powelletal24}. These effects will be essential when applying the CLF framework to flux-limited observational samples. In particular, selection effects can modify both the observed luminosity distribution and the apparent central/satellite composition of the AGN population. In addition to these effects, another important template would be the redshift selection of observational samples. While the analytic parameter model of Section~\ref{sec:zmodel} provides an
effective and controllably extrapolable prescription for the CLF across
redshift we have not tested its predictive power for a broad distribution of
redshifts, as is usually the case with observational samples
\citep[e.g.,][]{Alametal21, rossetal09, shenetal07, myersetal07a, dunneetal26, rosadoetal26}. In our subsequent work, we propose to construct a mock catalog of AGN/quasars using the TNG simulations through a spectral-energy-distribution modeling \citep{duttaetal26C} where we propose to model the observational effects as well as the redshift selection functions to mimic a real sample with full control on systematics. A validation of our work on mock samples would provide the necessary steps to utilize it for current and upcoming AGN/quasar surveys.

\section{Summary of Results}

Our measurements from TNG300-1 and the forward-modeling analysis show that the AGN--halo connection depends systematically on halo mass, luminosity, central/satellite status, and redshift. Our main results are:

\begin{itemize}

\item \textbf{Central AGN activity has a characteristic halo-mass scale at intermediate redshifts.}
The central CLF normalization peaks at
$\log(M_{\mathrm{h}}/M_\odot)\approx11.5$--$12$ and declines towards group- and cluster-scale halos. The overall halo-mass dependence remains broadly stable with redshift, while the characteristic luminosity $L_\star$ decreases towards lower redshift.

\item \textbf{Centrals and satellites both require a bright-end component, but have distinct luminosity-halo mass relations.}
A Schechter$+$lognormal model provides a better description of the luminosity distribution than a pure Schechter function, which underpredicts the brightest AGN across halo mass and redshift. The characteristic luminosity $L_\star$ for central AGN increases with halo mass, approximately as $\log L_{\star,\mathrm{c}}\propto0.7\log M_{\mathrm{h}}$, whereas the satellite $L_\star$ is approximately independent of host halo mass, with $\log(L_{\star,\mathrm{s}}/\mathrm{erg\,s^{-1}})\approx43.8$.

\item \textbf{AGN distribution evolves over the intermediate redshift; but is primarily a luminosity evolution.}
The characteristic luminosity $L_\star$ of both central and satellite AGN decreases towards lower redshift, while their overall halo-mass dependence remains broadly stable. The cosmic evolution mainly changes the typical luminosity of AGN activity rather than the halo-mass scale where it is most efficiently hosted.

\item \textbf{The one-halo term is essential for constraining satellite AGN.}
Observations on small scales probe the central-satellite and satellite-satellite pairs and are sensitive to both satellite occupation and their intra-halo spatial distribution. In TNG300-1, satellite AGN are better described by an Einasto than an NFW profile, with the concentration varying systematically with host halo mass and luminosity threshold.

\item \textbf{The CLF model is tested across different simulations.}
The functional form of the CLF is robust to the galaxy-formation model. In SIMBA the CLF has a similar shape, but its normalization and characteristic luminosity differ, so the parameter values must be calibrated for each model or against data.

\end{itemize}

The conditional luminosity function framework provides a practical, physically interpretable framework for linking AGN accretion, host halo mass, and large-scale structure. Applying this framework to forthcoming wide-area, multi-wavelength AGN surveys, through realistic mock catalogs that incorporate obscuration, variability, and selection effects, will be the decisive test of whether the physical trends identified here can be recovered from realistic survey data.

\section*{Acknowledgements}

SC acknowledges financial support from ANRF through the POWER Fellowship (SPF/2022/000084). AC acknowledges financial support from UGC through UGC-NET Junior Research Fellowship. SC also thanks the Inter University Center for Astronomy and Astrophysics for usage of their facilities through the IUCAA associateship program. The authors thank the anonymous referee for many useful comments, and particularly for suggesting the analysis that led to testing the CLF beyond halo mass.

\section*{Data Availability}

The IllustrisTNG simulation data are publicly available from the \url{https://www.tng-project.org/} website. The SIMBA simulation data are publicly available from the \url{http://simba.roe.ac.uk/} website.



\bibliographystyle{mnras}
\bibliography{example} 




\appendix

\section{Comparison with SIMBA}
\label{app:simba}

We check the robustness of the CLF trends to the choice of galaxy-formation model by comparing the AGN CLFs measured in IllustrisTNG with those obtained from the SIMBA simulation \citep{Dave2019}. SIMBA adopts a $\Lambda$CDM cosmology consistent with \citet{Planck14} and evolves the baryonic and dark matter components using the meshless finite-mass (MFM) hydrodynamic method implemented in \textsc{GIZMO} \citep{Hopkins2015, Hopkins2017}. In contrast to IllustrisTNG, SIMBA employs torque-limited accretion for black holes accreting from cold interstellar gas and Bondi--Hoyle--Lyttleton accretion for hot gas. Its feedback model includes radiative and jet modes, together with X-ray feedback \citep{Dave2019}. These differences provide a useful test of whether the CLF structure identified in TNG reflects a generic relationship between AGN luminosity and halo mass or is strongly dependent on the adopted subgrid physics.

\begin{figure}
\centering
\includegraphics[width=0.45\textwidth]{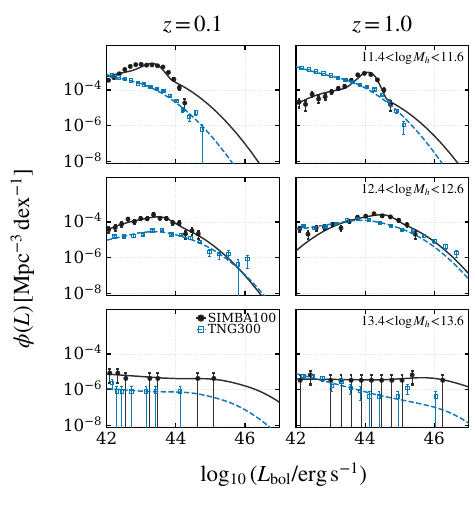}
\caption{Comparison of the conditional luminosity function of central AGN between IllustrisTNG and SIMBA. The three rows show representative host halo-mass bins, while the two columns correspond to $z=0.1$ and $z=1$. The TNG and SIMBA CLFs exhibit broadly consistent functional behaviour across halo mass and redshift, indicating that the overall shape of the central AGN luminosity distribution is not strongly dependent on the particular simulation. However, the two simulations differ quantitatively in their CLF amplitudes and characteristic luminosity scales. The comparison therefore supports a common functional description while demonstrating that its parameter values are simulation dependent.}
\label{fig:Central_SIMBA}
\end{figure}

\begin{figure}
\centering
\includegraphics[width=0.45\textwidth]{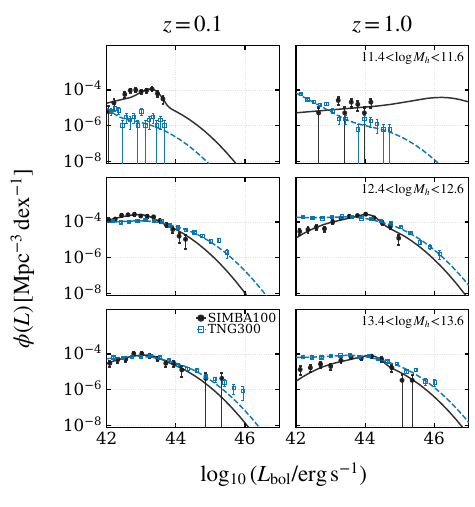}
\caption{Same as Fig.~\ref{fig:Central_SIMBA}, but for satellite AGN. The TNG and SIMBA satellite CLFs show broadly similar functional behaviour across the three representative halo-mass bins and between $z=0.1$ and $z=1$. The absolute CLF values, normalization, and characteristic luminosity scale, however, differ between the two simulations. This indicates that the qualitative structure of the satellite CLF is comparatively robust, whereas its quantitative calibration depends on the underlying black-hole accretion and feedback model.}
\label{fig:Satellite_SIMBA}
\end{figure}

We compare the central and satellite CLFs at $z=0.1$ and $z=1$ in three representative halo-mass bins. The results are shown in Fig.~\ref{fig:Central_SIMBA} for central AGN and in Fig.~\ref{fig:Satellite_SIMBA} for satellite AGN. The comparison is made using the same CLF definition adopted throughout this work, namely the number of AGN per unit logarithmic luminosity interval in a finite halo-mass bin. The TNG and SIMBA measurements are therefore compared directly in the $(L,M_{\rm h},z)$ space without attempting to recalibrate the SIMBA CLFs to the TNG parametrization.

For central AGN, the two simulations show broadly similar functional behaviour of the CLF across halo mass and redshift. The luminosity distributions exhibit comparable overall shapes, with a characteristic luminosity scale and a decline in the abundance of AGN toward the high-luminosity end. The broad agreement with the HOD in both simulations have been reported by \citet{Chowdhary&Chatterjee2025}. The agreements in CLF suggests that the models are not unique to the particular implementation of black-hole growth and feedback in IllustrisTNG. However, the two simulations do not agree quantitatively. The CLF amplitudes and characteristic luminosity scales differ systematically between TNG and SIMBA, with the magnitude of the discrepancy depending on halo mass and redshift. Thus, while the functional form provides a useful common description, the numerical values of its parameters cannot be assumed to be universal across simulations.

A similar result is obtained for satellite AGN. The TNG and SIMBA satellite CLFs again display broadly consistent shapes over the luminosity range where both simulations are well sampled. The dependence of the CLF on halo mass and its evolution between $z=1$ and $z=0.1$ follow the same general pattern, indicating that the satellite luminosity distribution retains a common qualitative structure despite the substantially different implementations of black-hole accretion and feedback. Nevertheless, the absolute CLF values are different. In particular, the normalization and luminosity scale of the satellite population are not identical between TNG and SIMBA, and the differences vary with halo mass and redshift.

\begin{figure*}
\centering
\includegraphics[width=0.9\linewidth]{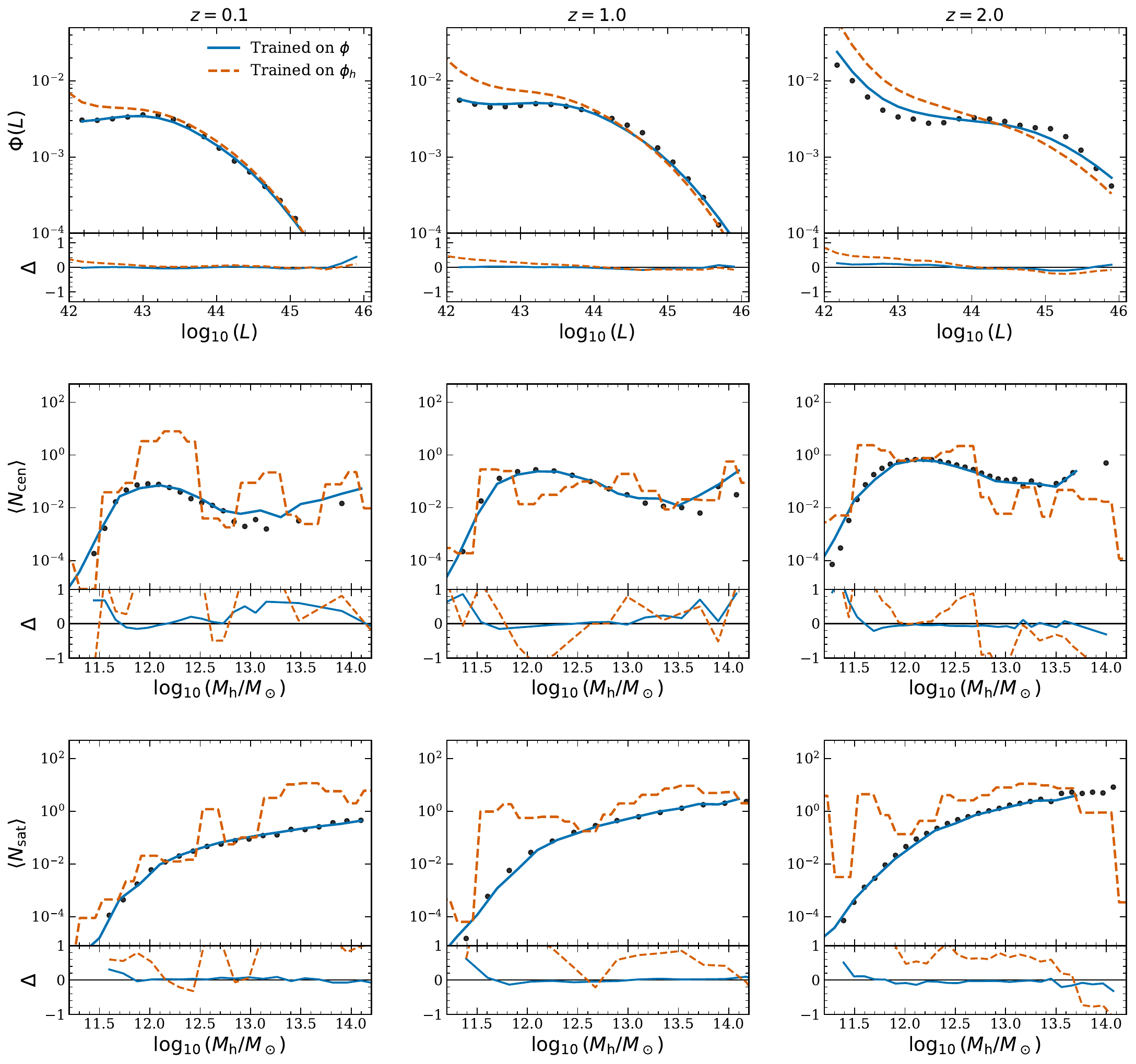}
\caption{Validation of the two CLF representations used as targets for the gradient-boosted regression. \textbf{Top:} global AGN luminosity function reconstructed using the GBR trained on the halo-mass-bin-integrated CLF $\phi$ (solid) and the conventional per-halo CLF $\phi_{\rm h}$ (dashed), compared with the direct measurement from the simulation (markers). \textbf{Middle:} corresponding central mean occupation function. \textbf{Bottom:} corresponding satellite mean occupation function. In all cases, the $\phi$-based regression provides a closer reconstruction of the directly measured quantities.}
\label{fig:LF_comp}
\end{figure*}
The comparison therefore leads to an important distinction between the shape and the calibration of the CLF. The broad functional behaviour of both central and satellite AGN populations appears to be reasonably robust to the choice of simulation, whereas the numerical values of the CLF are simulation dependent. This is expected because the AGN luminosity distribution is determined by the instantaneous black-hole accretion rate, which is sensitive to the treatment of gas accretion, black-hole growth, and feedback. In particular, the torque-limited accretion prescription in SIMBA differs substantially from the Bondi-based accretion model adopted in IllustrisTNG, providing a natural source of quantitative differences in the predicted luminosity distributions. We therefore interpret the TNG-calibrated CLF model primarily as a physically motivated parametrization of the shape of the AGN luminosity distribution rather than as a universal set of parameter values. The agreement with SIMBA supports the use of a common functional description for central and satellite CLFs, while the differences in normalization and luminosity scale highlight the need to calibrate its parameters against either a particular galaxy-formation model or, ultimately, observational data. A systematic comparison across additional simulations would be required to separate robust CLF features from those that arise from specific subgrid prescriptions.

\section{Choice of CLF Definition for Predictive Modeling}
\label{app:gbr}

The CLF can be defined either as the bin-integrated quantity $\phi(L|M_{\rm h},z)$ adopted throughout this work or, following the conventional definition in the CLF literature, as the mean CLF per halo, $\phi_{\rm h}(L|M_{\rm h},z)$. The two definitions are related through the number of halos in each mass bin and the simulation volume (Equation~\ref{eq:clf_definition}). Although they contain the same underlying information, their numerical behaviour across halo-mass bins is different. Since our objective is to construct a continuous predictive model from the discrete simulation measurements, it is therefore important to establish which representation provides the more reliable reconstruction of observable quantities.

The analytic parameter model of Section~\ref{sec:zmodel} is our fiducial choice
for the forward-modeling results presented throughout this work. The
gradient-boosted regression introduced here is used solely as a complementary,
non-parametric cross-check: both to validate that the analytic forms do not
discard significant structure, and to establish which CLF definition
($\phi$ versus $\phi_{\mathrm{h}}$) is better suited to
predictive modeling. It does not alter the LF, 2PCF, or MOF results reported
elsewhere.

We investigate this, using a Gradient Boosted Regressor (GBR). The GBR is trained on the best-fitting CLF parameters obtained from the individual $(M_{\rm h},z)$ bins, using halo mass and redshift as the input variables. The regression is performed independently for central and satellite AGN. For each representation, the resulting predicted CLF parameters are used to reconstruct the CLF continuously across halo mass and redshift. These predicted CLFs are then propagated through the same forward-modeling procedure used throughout this work to obtain the global AGN luminosity function and the mean occupation function. We perform this test separately using $\phi$ and the conventional per-halo quantity $\phi_{\rm h}$. Figure~\ref{fig:LF_comp} compares the resulting luminosity functions and mean occupation functions with the measurements obtained directly from the simulation. The top panel shows the recovery of the global luminosity function, while the middle and bottom panels show the recovery of the central and satellite MOFs, respectively.

The two approaches do not perform equivalently. Although both GBR models reproduce the broad trends of the simulation, the model trained using $\phi$ provides a closer reconstruction of the directly measured quantities. In particular, the $\phi$-based model reproduces the global luminosity function more accurately over the luminosity range considered and gives a better simultaneous recovery of the central and satellite MOFs. The residuals in Fig.~\ref{fig:LF_comp} show that the discrepancy between the two approaches is not restricted to a single luminosity or halo-mass regime, but accumulates when the predicted CLFs are integrated over the halo population. This difference arises because the two CLF definitions place different numerical weights on the halo-mass bins. The quantity $\phi$ retains the total AGN contribution from all halos within a mass bin and therefore preserves the abundance of AGN contributing to the global luminosity function. In contrast, $\phi_{\rm h}$ describes the luminosity distribution normalized on a per-halo basis. Recovering the global LF from the latter consequently requires an additional weighting by the abundance of halos in each mass bin. In a regression framework, errors in the predicted per-halo CLF parameters can therefore propagate non-linearly through this halo-abundance weighting when the CLF is integrated over the halo mass function.

The same consideration is particularly important for the MOF. The MOF is obtained by integrating the CLF over luminosity and normalizing by the number of halos in the corresponding mass bin (Equation~\ref{eqn:MOF}). The $\phi$ representation provides a more stable reconstruction of this quantity in our tests.

We use $\phi$ as the target quantity for the predictive CLF model in this work. This choice is empirical rather than a statement that $\phi_{\rm h}$ is intrinsically less physical. The two definitions are mathematically related and contain equivalent information when measured exactly. The advantage of $\phi$ arises in the present application because the regression is performed on finite, noisy measurements and the predicted CLF is subsequently propagated through integrals over halo mass and luminosity. The $\phi$ representation gives the more accurate end-to-end reconstruction of the observables of interest. Once trained on $\phi$, the GBR provides a continuous mapping between halo mass, redshift, and the CLF parameters. This enables the CLF to be evaluated at arbitrary points within the sampled $(M_{\rm h},z)$ domain rather than only at the discrete simulation snapshots and halo-mass bins.

\section{Redshift dependence of the satellite profiles}
\label{app:onehalo}
\begin{table}
\centering
\caption{Einasto parameters of the stacked satellite-AGN profiles in TNG300-1
as a function of redshift, for the two host-mass bins that host most satellite
AGN. $c\equiv R_{200}/r_{-2}$.}
\label{tab:prof_z}
\begin{tabular}{ccccc}
\hline
 & \multicolumn{2}{c}{$10^{12}$--$10^{13}\,M_\odot$} & \multicolumn{2}{c}{$10^{13}$--$10^{14}\,M_\odot$} \\
$z$ & $c$ & $\alpha_{\rm E}$ & $c$ & $\alpha_{\rm E}$ \\
\hline
\multicolumn{5}{c}{$L_{\rm bol}>10^{42}\,{\rm erg\,s^{-1}}$} \\
\hline
0.1 & 3.24 & 0.45 & 1.55 & 0.54 \\
0.7 & 2.91 & 0.63 & 1.78 & 0.61 \\
1.0 & 2.76 & 0.67 & 1.82 & 0.54 \\
1.5 & 2.79 & 0.75 & 2.18 & 0.57 \\
2.0 & 2.70 & 0.81 & 2.36 & 0.66 \\
\hline
\multicolumn{5}{c}{$L_{\rm bol}>10^{44}\,{\rm erg\,s^{-1}}$} \\
\hline
0.1 & 4.49 & 0.42 & 1.84 & 0.50 \\
0.7 & 3.50 & 0.58 & 2.08 & 0.83 \\
1.0 & 3.33 & 0.62 & 2.24 & 0.51 \\
1.5 & 3.43 & 0.67 & 2.71 & 0.53 \\
2.0 & 3.41 & 0.66 & 2.86 & 0.78 \\
\hline
\end{tabular}
\end{table}

\begin{figure*}
\centering
\includegraphics[width=15cm]{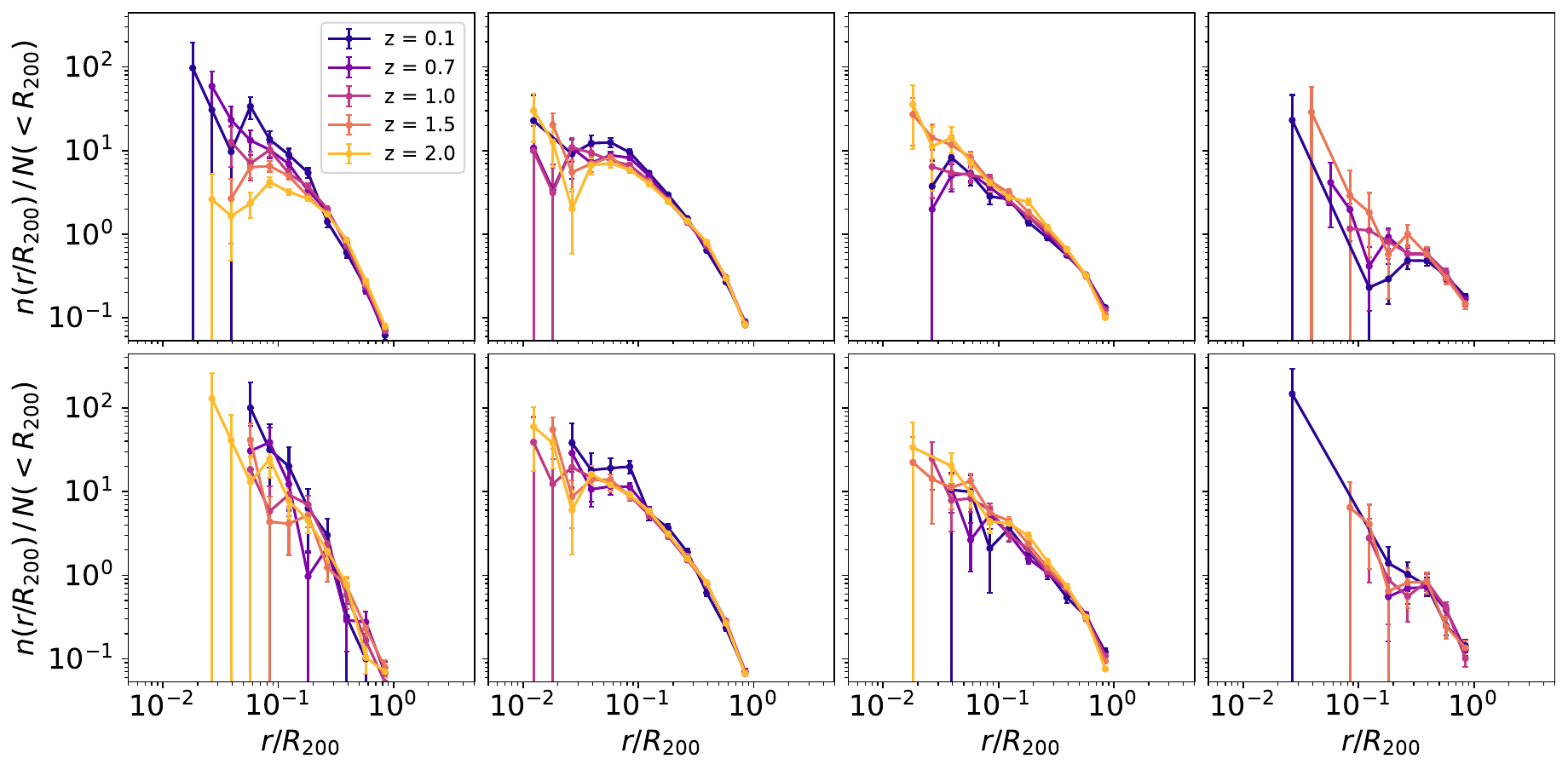}
\caption{Stacked radial profiles of satellite AGN in TNG300-1 at $z=0.1$, 0.7, 1, 1.5 and 2 (colours), for $L_{\rm bol}>10^{42}$ (top) and $>10^{44}\,{\rm erg\,s^{-1}}$ (bottom), in host-mass bins of $10^{11}$--$10^{12}$, $10^{12}$--$10^{13}$, $10^{13}$--$10^{14}$ and $10^{14}$--$10^{15}\,M_\odot$ (left to right). Each profile is normalised to unit number inside $R_{200}$, so that only the shapes are compared. Error bars are Poisson.}
\label{fig:prof_shapes}
\end{figure*}

We measure the profiles at
the other redshifts and test how the choice of profile affects the predicted
clustering.

\subsection{Measured profiles}
\label{app:robust_profiles}

We repeat the measurement of Section~\ref{sec:radial} at $z=0.1$, 0.7, 1.5 and
2 with the same method: distances of satellite AGN from the centre of their host
halo in units of $R_{200}$, with periodic boundaries, stacked in one-decade bins
of host mass and normalised per host halo, for $L_{\rm bol}>10^{42}$ and
$>10^{44}\,{\rm erg\,s^{-1}}$. The $z=1$ measurement reproduces
Table~\ref{tab:radial}. The Einasto form is strongly preferred by the BIC.
Table~\ref{tab:prof_z} lists the Einasto
parameters in the $10^{12}$--$10^{13}$ and $10^{13}$--$10^{14}\,M_\odot$ bins,
which host most satellite AGN and contribute most of the one-halo pairs.

Fig.~\ref{fig:prof_shapes} compares the stacked profiles directly, normalised to
unit number inside $R_{200}$ so that only their shapes are compared. Outside
$\approx0.2\,R_{200}$, which contains most satellites, the profiles at
different redshifts coincide in every mass bin; the differences are confined to
the inner halo. A fit-independent measure gives the same picture: the fraction
of satellites with $L_{\rm bol}>10^{42}\,{\rm erg\,s^{-1}}$ inside
$0.3\,R_{200}$ of $10^{12}$--$10^{13}\,M_\odot$ halos is 0.155, 0.140, 0.139
and 0.132 at $z=0.7$, 1, 1.5 and 2. The $z=0.1$ profiles, outside the redshift
range of the clustering predictions, are more concentrated in low-mass hosts and
less concentrated in group-mass hosts than at $z\ge0.7$.

\begin{figure*}
\centering
\includegraphics[width=15cm]{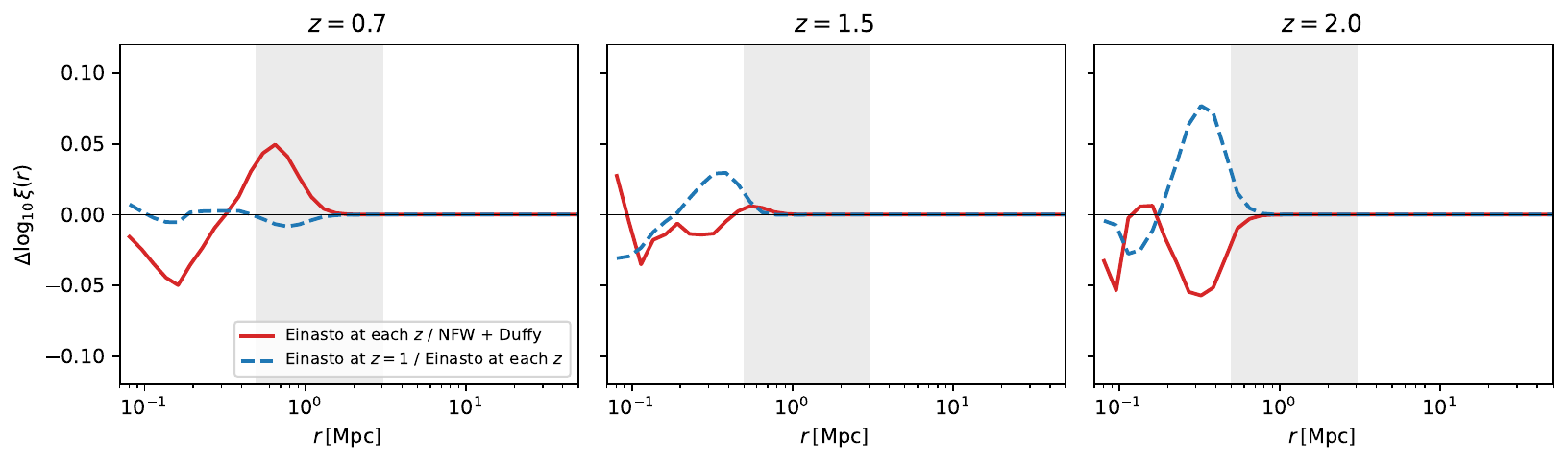}
\caption{Effect of the satellite profile on the predicted $\xi(r)$ for
$L_{\rm bol}>10^{44}\,{\rm erg\,s^{-1}}$ at $z=0.7$, 1.5 and 2. All
predictions share the occupations, halo mass function, bias and two-halo term
of Fig.~\ref{fig:mof_2pcf_reconstruction} and differ only in the one-halo
profile. Solid: Einasto profiles measured at each redshift relative to the NFW
profile with the \citet{Duffy2008} concentration. Dashed: the $z=1$ Einasto
profiles relative to those measured at each redshift. The grey band marks
0.5--3\,Mpc.}
\label{fig:prof_ratio}
\end{figure*}
\subsection{Effect on the predicted clustering}
\label{app:prof_clustering}

We recompute the predictions of Fig.~\ref{fig:mof_2pcf_reconstruction}
($L_{\rm bol}>10^{44}\,{\rm erg\,s^{-1}}$) with otherwise identical inputs
(occupations, halo mass function, bias and two-halo term), changing only the
satellite profile in the one-halo term. We compare three choices: the NFW
profile with the \citet{Duffy2008} concentration, the Einasto profiles measured at each
redshift, and the $z=1$ Einasto profiles at all redshifts.
Fig.~\ref{fig:prof_ratio} shows the differences in $\log_{10}\xi(r)$.

Above $\approx2$\,Mpc the three predictions coincide, as they must, since only
the one-halo term differs. Using the $z=1$ profiles instead of those measured at
each redshift changes $\xi(r)$ by $\le0.015$\,dex above 0.5\,Mpc at all three
redshifts, and by $\le0.03$\,dex below 0.5\,Mpc at $z=0.7$ and 1.5. The
largest difference, 0.08\,dex near 0.3\,Mpc at $z=2$, reflects the increase of
the concentration of group-mass halos with redshift
(Table~\ref{tab:prof_z}). Replacing the NFW profile by the measured Einasto
profiles changes $\xi(r)$ by $\le0.06$\,dex on all scales. These differences
are small compared with the residuals of the model with respect to the
simulation, which are 0.3--0.4\,dex at 0.5--3\,Mpc at all three redshifts
(Fig.~\ref{fig:mof_2pcf_reconstruction}).

\section{Looking Beyond Halo Mass}
\label{app:assembly}

In our analysis, we have assumed the AGN occupation to be dependent on halo mass only. We note that this assumption has limitations and we performed tests for quantifying the assembly bias \citep[e.g.,][]{Klypin2011} related to this analysis. We restricted our analysis to $z=1$ to recover the trends observed in the limitations of our mass dependent approach in construction of the CLF and the HOD.

We characterise each halo at $z=1$, by 
two secondary properties, halo concentration and large-scale environment. As a proxy for halo
concentration we use $V_{\rm max}/V_{200}$, where $V_{\rm max}$ is the maximum
circular velocity of the central subhalo and $V_{200}=(GM_{200}/R_{200})^{1/2}$  \citep[][]{Klypin2011,Prada2012,Zehavi2018}.
For an NFW halo this ratio increases monotonically with concentration, and at fixed mass more concentrated halos formed
earlier. As a measure of large-scale environment we use
$N_5$, the number of halos with $M_{200}>10^{11}\,M_\odot$ within a comoving
sphere of radius $5\,h^{-1}\,{\rm Mpc}$ around each halo, excluding the halo
itself and accounting for the periodic boundaries \citep{Haas2012,Muldrew2012}. Within each $0.2$-dex bin of 
$M_{200}$ containing at least 40 halos, we rank the halos separately by each 
secondary property and compare the upper and lower quartiles, following the standard approach of assembly-bias studies \citep{Croton2007}. The sample
contains $3.2\times10^{5}$ halos with $M_{200}>10^{11}\,M_\odot$ and
$1.07\times10^{5}$ AGN with $L_{\rm bol}>10^{42}\,{\rm erg\,s^{-1}}$
($7.7\times10^{4}$ centrals and $3.0\times10^{4}$ satellites), selected as in
Section 2.

\begin{figure*}
\centering
\includegraphics[width=15cm]{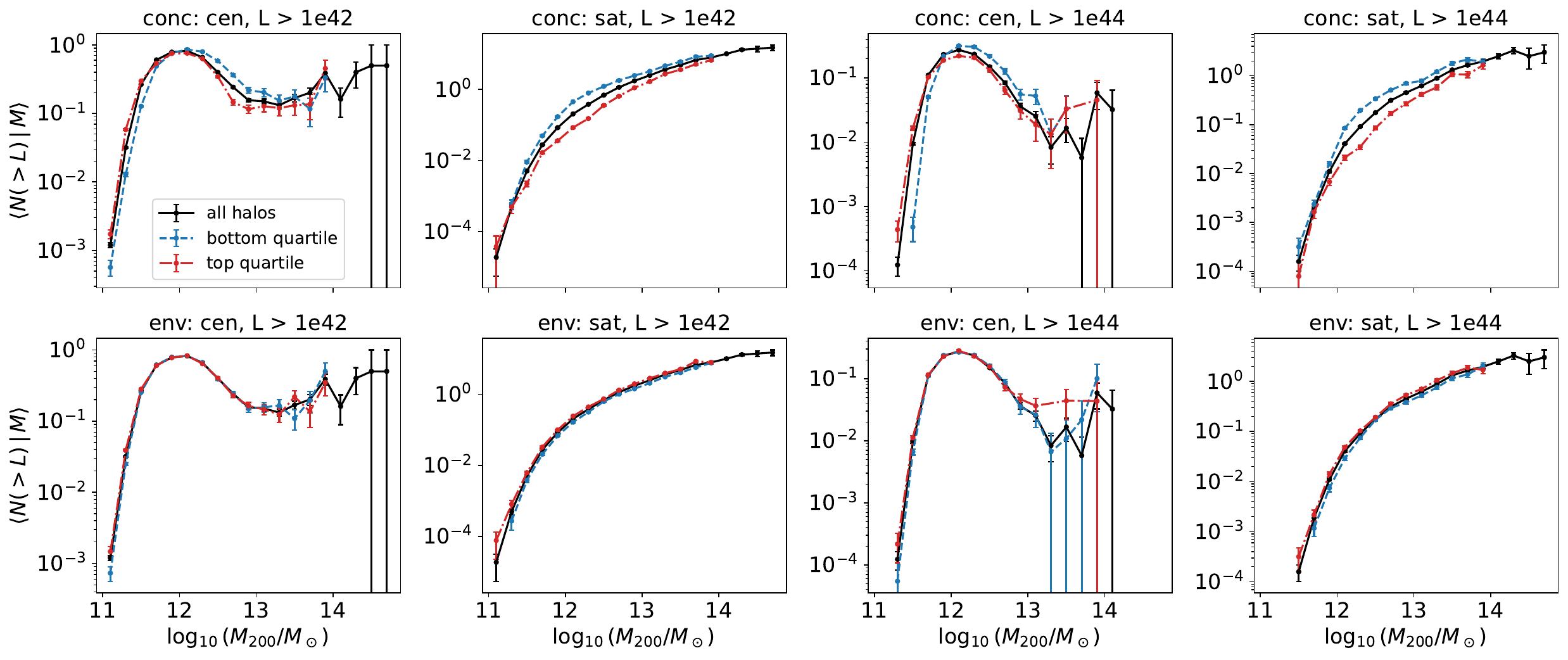}
\caption{Mean occupation function of AGN in TNG300-1 at $z=1$ in the top
(red, dot-dashed) and bottom (blue, dashed) quartiles of a secondary halo
property at fixed halo mass, compared with all halos (black, solid). Upper
row: concentration proxy $V_{\rm max}/V_{200}$; lower row: environment $N_5$.
Columns, left to right: central and satellite AGN with
$L_{\rm bol}>10^{42}\,{\rm erg\,s^{-1}}$, and central and satellite AGN with
$L_{\rm bol}>10^{44}\,{\rm erg\,s^{-1}}$. Quartiles are defined within
$0.2$-dex bins of $M_{200}$. Error bars are Poisson.}
\label{fig:ab_mof}
\end{figure*}

For each quartile $q$ we compute the MOF as the mean number of AGN per halo of
that quartile, and the CLF $\phi$ of Section 3
multiplied by $N_{\rm h}/N_{{\rm h},q}$, the ratio of the number of halos in
the mass bin to the number in the quartile. Fig.~\ref{fig:ab_mof} compares the MOF of the upper and lower quartiles in concentration (top row) and environment (bottom row), with the full sample. 
Columns represent central and satellite AGN above 
$L_{\rm bol}>10^{42}$ and $10^{44}\,{\rm erg\,s^{-1}}$. At a fixed halo mass, 
satellite AGN are more numerous in low-concentration halos by 
factors of 3-5 at $10^{11.5}$-$10^{12.5}\,M_\odot$, and $\approx1.5$ 
above $10^{13.5}\,M_\odot$. Central AGN show a mass-dependent trend. The central occupation 
peak shifts to lower masses for high-concentration halos. High-concentration 
halos have 2-5 times higher occupation below $10^{11.5}\,M_\odot$, comparable occupation 
near the peak ($10^{11.7}$-$10^{12.1}\,M_\odot$), and 1.6-2.5 times lower occupation 
at $10^{12.5}$-$10^{13.1}\,M_\odot$. The effect of environment is weak. Satellite occupation is 
0.1-0.2 dex higher in dense environments, whereas central occupation stays nearly unchanged.

\begin{figure*}[t]
\centering
\includegraphics[width=15cm]{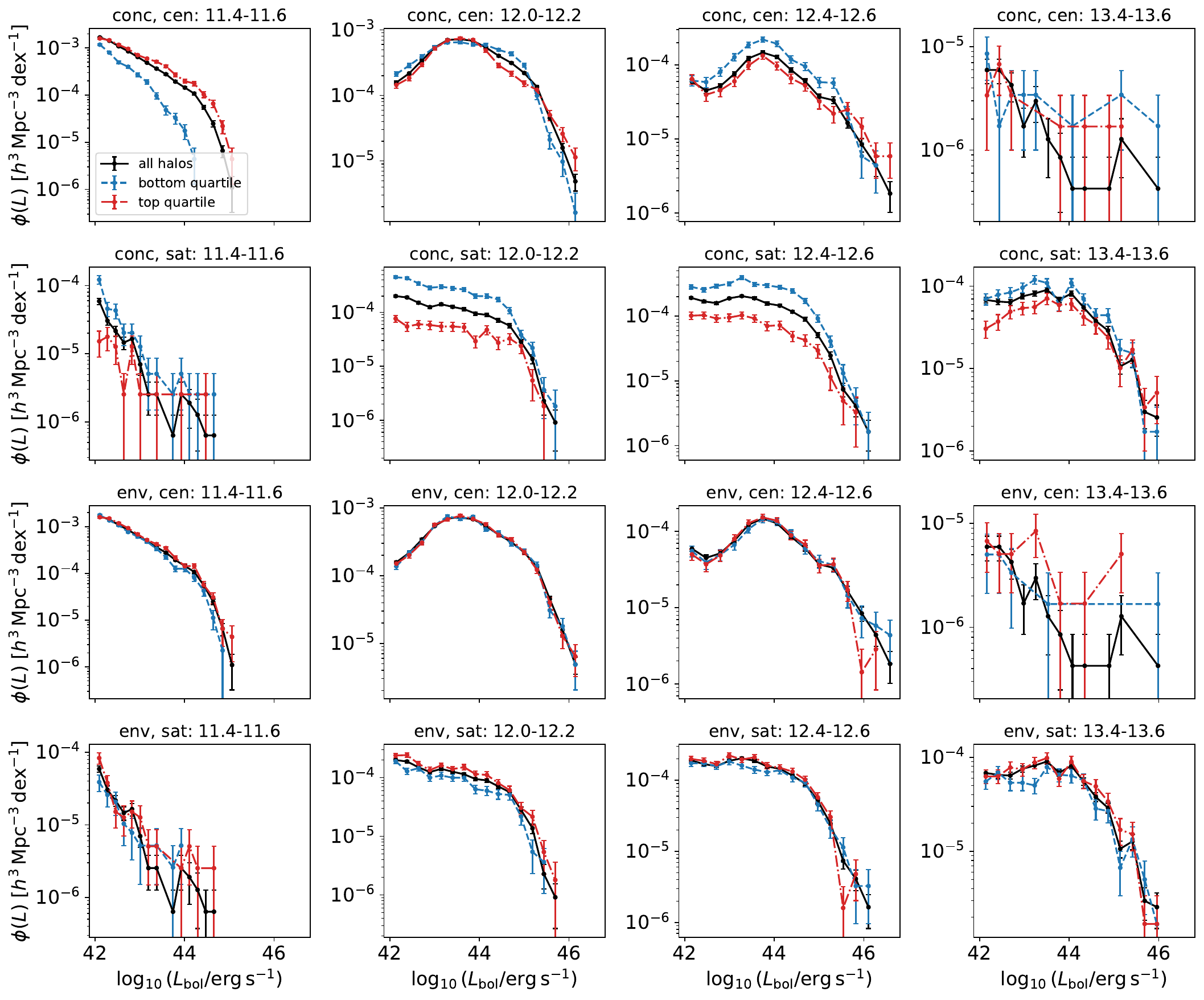}
\caption{CLF of AGN in TNG300-1 at $z=1$ in the top (red) and bottom (blue)
quartiles of a secondary halo property, compared with all halos (black), in
selected $0.2$-dex halo-mass bins (columns). Rows, top to bottom: central and
satellite AGN split by concentration, and central and satellite AGN split by
environment. Halos in the highest-mass bin are too few to be split into
quartiles. Error bars are Poisson.}
\label{fig:ab_clf}
\end{figure*}
\begin{figure}
\centering
\includegraphics[width=\columnwidth]{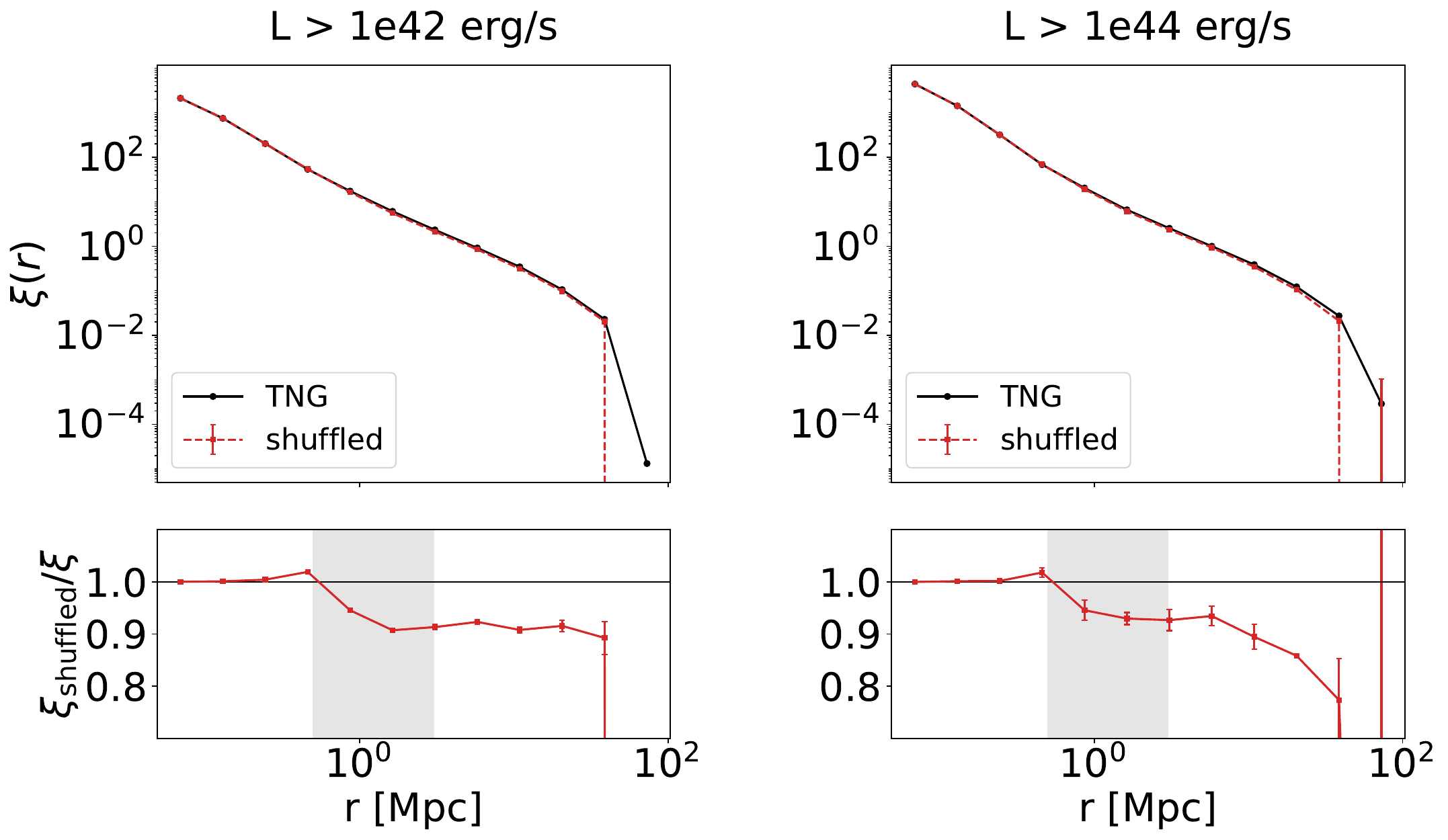}
\caption{Real-space $\xi(r)$ of AGN in TNG300-1 at $z=1$ (black) and after
shuffling the AGN populations among halos of the same mass (red; mean and
scatter of five realisations), for $L_{\rm bol}>10^{42}$ (left) and
$>10^{44}\,{\rm erg\,s^{-1}}$ (right). Lower panels: ratio of the shuffled to
the original $\xi(r)$. The shuffle preserves the one-halo pairs, so the ratio
is unity on small scales; on larger scales it measures the clustering that a
model depending on halo mass alone does not capture. The grey band marks
0.5--3\,Mpc.}
\label{fig:ab_shuffle}
\end{figure}

Fig.~\ref{fig:ab_clf} shows the scaled CLFs across selected halo-mass bins for central and 
satellite AGN, split by concentration and environment. In $10^{12}$-$10^{12.6}\,M_\odot$ halos,
the satellite CLF of low-concentration halos is higher by factors of 2-5 across luminosities. 
For central AGN, high-concentration halos show a high-luminosity 
extension of $\approx0.5$-1 dex at $10^{11.4}$--$10^{11.6}\,M_\odot$, while the CLFs converge 
near the occupation peak. At $10^{12.4}$-$10^{12.6}\,M_\odot$, low-concentration halos have 
1.5-2 times higher central CLFs below $L_{\rm bol}\approx10^{44.5}\,{\rm erg\,s^{-1}}$. 
Environment barely affects central CLFs but increases satellite CLFs by $\lesssim0.2$ dex without changing their shape.

To isolate the impact of secondary halo properties, we shuffle AGN populations, including their 
luminosities and positions relative to halo centres, among halos within the same $0.2$-dex mass 
bins. This preserves the CLF, MOF, and one-halo pairs while removing correlations 
with halo properties beyond mass. Fig.~\ref{fig:ab_shuffle} shows that the shuffled clustering agrees 
with the original below $\approx0.5\,{\rm Mpc}$ but is lower by 5--14\% on scales of 0.9--20\,Mpc, 
with similar differences extending to 40\,Mpc for the lower luminosity threshold. The scatter among 
five shuffled realizations is $\lesssim0.03$ below 20\,Mpc. This is much smaller than the 0.3--0.4\,dex residuals of the forward model at 0.5--3\,Mpc (Figs.~\ref{fig:clf_reconstruction} and~\ref{fig:mof_2pcf_reconstruction}).

\bsp	
\label{lastpage}
\end{document}